\documentclass[%
 reprint,
 amsmath,amssymb,
 aps,
 prl
]{revtex4-2}

\usepackage{graphicx}
\usepackage{dcolumn}
\usepackage{bm}
\usepackage{xcolor} 

\usepackage{tikz}  \usetikzlibrary{arrows.meta,positioning}
\usepackage{booktabs}
 
\usepackage{hyperref}

\usepackage[T1]{fontenc}

\usepackage{physics} 
\usepackage{algpseudocode}
\usepackage{algorithm}
\usepackage{comment}

\renewcommand{\eqref}[1]{Eq.~(\ref{#1})}
\renewcommand{\i}{\mathrm{i}}
\newcommand{\e}{\mathrm{e}}
\newcommand{\true}{\texttt{True}}
\newcommand{\false}{\texttt{False}}

\algnewcommand\algorithmicinput{\textbf{Input:}}
\algnewcommand\Input{\item[\algorithmicinput]}

\begin{document}

\title{Time-Dependent Variational Principle for Locally Purified Density Operators}%

\author{Daniel Siciliano}
\email{daniel.siciliano@uni-ulm.de}

\author{Thibaut Lacroix}
\email{thibaut.lacroix@uni-ulm.de}

\author{Martin B. Plenio}
\email{martin.plenio@uni-ulm.de}

\affiliation{Institute of Theoretical Physics \& IQST, Ulm University, Albert-Einstein-Allee 11, 89081 Ulm, Germany}

\date{\today}

\begin{abstract}
Tensor network states are established as powerful ansätze for quantum many-body states. 
When studying one-dimensional open systems, matrix product operators have been extensively used to represent density matrices, but this ansatz is generally not positive semi--definite, exposing state-of-the-art algorithms to the risk of producing unphysical states. 
Here, we combine TDVP sweeps with an ancilla representation of Lindblad jumps to evolve locally purified density operators.
The factorization preserves positivity under compression.
We benchmark boundary-driven XXZ chains and GHZ fidelities against exact results and demonstrate constrained search for a collective-decay dark state.
\end{abstract}

\maketitle

\begin{figure}[t]
    \centering
    \includegraphics[width=\linewidth]{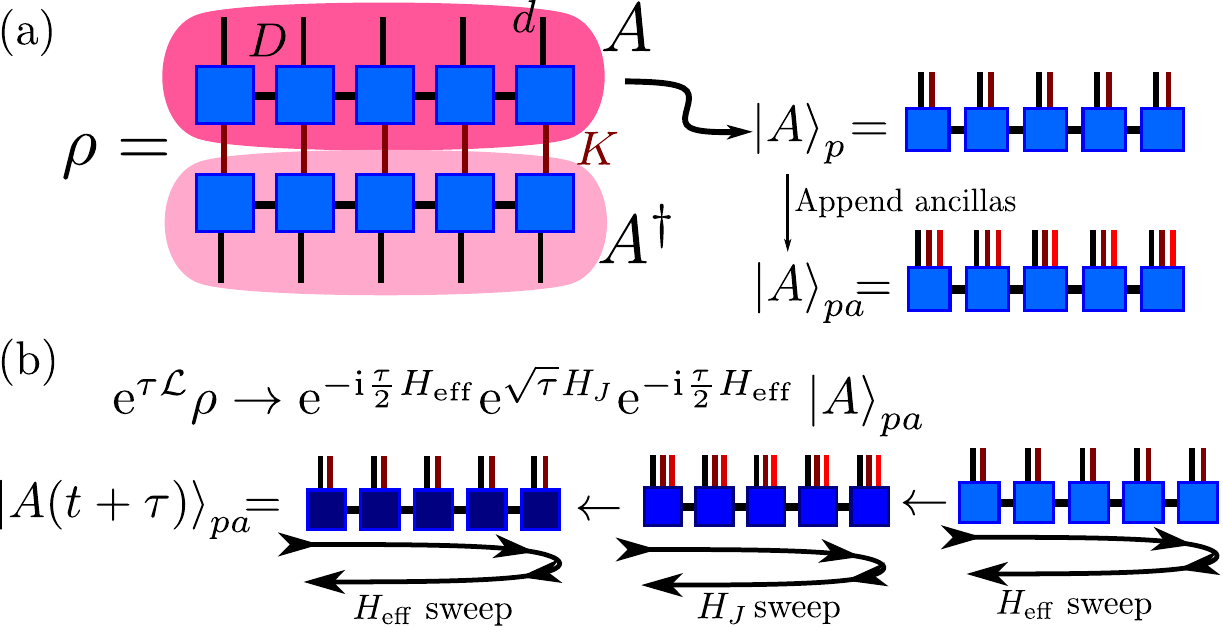}
    \caption{TDVP algorithm for LPDOs. (a) A density matrix $\rho$ can be expressed as an LPDO $AA^\dagger$. 
    Vectorizing $A$ gives the purification $\ket{A}_p$.
    Appending ancillary degrees of freedom we obtained an extended purification $\ket{A}_{pa}$. 
    (b) The time evolution of the state can be trotterized so to separate the effective Hamiltonian evolution from the jumps. The time evolution under the resulting maps is generated by non--Hermitian Hamiltonians \(H_\text{eff}\) and \(H_J\), and the resulting time steps can be implemented via TDVP.
    In the picture example we assume the Lindbladian contains only one set of commuting jump operators.}
    \label{fig:schematics}
\end{figure}

\paragraph{Introduction.---}
The classical simulation of quantum many-body physics has greatly benefited from the development of tensor network methods, which allow for the efficient simulation of large systems with moderate entanglement~\cite{white_density_1992, ostlund_thermodynamic_1995, OstlundPRB1997, PhysRevLett.93.207204, Schollw_ck_2011, orus_practical_2014, bridgeman_hand-waving_2017}. 
Inevitably, any realistic system will also be influenced by some environment, requiring an open quantum system description~\cite{breuer_theory_2007, rivas_open_2011}. 
There is a vast literature on the application of tensor network methods to open systems~\cite{RevModPhys.93.015008, lacroix2026tensornetworkmethodsnonperturbative}, and one dimensional open many--body systems are particularly well suited for a tensor network description, by representing their states as matrix product operators (MPOs).
Density matrices must be, by definition, positive semi-definite. 
However, the MPO ansatz does not preserve positive semi--definiteness, and checking this property is computationally hard~\cite{PhysRevLett.113.160503}. 
This can be an issue, for instance, when one cannot guarantee low errors across the whole evolution~\cite{PhysRevLett.93.207204} or when searching the steady state(s) of a Lindbladian with a closing gap~\cite{cui2015variational, PhysRevA.92.022116}.  
This problem has motivated the emergence of a different, positive, tensor-network ansatz for density operators called \emph{locally purified density operator} (LPDO) since the early works on tensor networks \cite{vidal_efficient_2004, PhysRevLett.93.207204}. 
In doing so, one writes the density matrix as 
\begin{equation}
    \rho = AA^\dagger
\end{equation}
where \(A\) is, once vectorized, a purification of \(\rho\) and can be interpreted as a pure state $\ket{A}_p$ in a larger Hilbert space (Fig.~\ref{fig:schematics}(a)). 
The purification \(A\) can then be represented as an MPO, guaranteeing positivity.\\
While it is not trivial to establish when a purification will have a favorable bond dimension scaling~\cite{Cuevas_2013}, both theoretical works and numerical evidence have shown that a large class of interesting states can be efficiently represented as LPDOs~\cite{PhysRevLett.107.137201, PhysRevB.91.045138, werner2016positive, Hauschild_Leviatan_Bardarson_Altman_Zaletel_Pollmann_2018, PhysRevB.105.195152}.
A time--evolution algorithm for purifications in one spatial dimension has been described in Ref.~\onlinecite{werner2016positive}, essentially implementing a locally purified version of the well-known time-evolving block decimation (TEBD) algorithm~\cite{vidal_efficient_2004}. 
This result has paved the way for the simulation of open many--body dynamics through purifications, but long-range interactions remain difficult to implement, especially when mediated by the dissipator. 
In this Letter, we derive a time-dependent variational principle (TDVP) algorithm~\cite{dirac_note_1930, frenkel_wave_1934, haegeman_time-dependent_2011, paeckel_time-evolution_2019} for purifications, capable of handling long-range interactions. We will refer to this new algorithm as LP-TDVP. 
We will first compare LP-TDVP with LP-TEBD, by considering the boundary-driven XXZ model. 
Afterwards, we show how LP-TDVP can be applied to collective dissipators.\\

\paragraph{Time-Dependent Variational Principle in brief.---} 
The standard TDVP algorithm evolves a quantum state $\ket{\psi}$ under the projected Schr\"odinger equation $\partial_t{\ket{\psi}} = -\mathrm{i}\mathcal{P}_{T_{\ket{\psi}}}H\ket{\psi}$, where $\mathcal{P}_{T_{\ket{\psi}}}$ is a projector onto a tangent space spanned by states that differ from $\ket{\psi}$ by $M$ contiguous sites.
In practice, only the one-site ($M=1$) and two-site ($M=2$) variants are used~\cite{paeckel_time-evolution_2019}.
The projection $\mathcal{P}_{T_{\ket{\psi}}}$ restricts the evolution to a particular manifold inside the full Hilbert space. The size of this manifold is controlled by the bond dimension $D$ of the MPS representation of $\ket{\psi}$.
The projection makes the equation of motion non-linear but it can be re-casted as a sequence of local linear $M$-site evolutions.
For two-site TDVP singular value decompositions (SVDs) split back local two-site tensors into a product of one-site tensors, thus allowing the bond dimension to grow.
The TDVP algorithm evolves sites sequentially through `sweeps' until the whole state has been evolved by one time step.
A density matrix might be similarly evolved, e.g., in vectorized form \(\left|\rho\right\rangle\rangle\), as an MPO, through a projected (non-Hermitian) Liouvillian $\partial_t\ket{{\rho}\rangle} = \mathcal{P}_{T_{\ket{\rho\rangle}}}\mathcal{L}\ket{\rho\rangle}$. 
In that case, however, the projection does not preserve positivity of the density matrix and, for closed system dynamics, does not conserve the total energy~\cite{heller_time_1976, joubert-doriol_problem-free_2015, reh_time-dependent_2021, houdayer_tensormixedstates_2026}.\\

\paragraph{LP-TDVP algorithm.---} 
Let us start with a generic Lindblad master equation \(\dot\rho = \mathcal{L}(\rho) \) with
\begin{align}
    \mathcal{L}(\rho)  &= -\i\comm{H}{\rho} + \sum_{k=1}^M\left(L_k\rho L_k^\dagger - \frac{1}{2}\acomm{L_k^\dagger L_k}{\rho} \right)\label{eq:Lindblad} \, ,
\end{align}
where $H$ is the system Hamiltonian and $L_k$ are the jump operators. 
We will write the time evolution generated by \eqref{eq:Lindblad} in terms of non-Hermitian Hamiltonians acting on purifications and ancillas.
Once these Hamiltonians are found, the TDVP algorithm can be formulated for LPDOs.
First, we split the Lindbladian as $\mathcal{L}=\sum_{k=0}^M\mathcal{L}_k$ with
\begin{align}
    \mathcal{L}_k (\rho) & = \left\{ \begin{matrix}
        -\i(H_{\text{eff}}\rho - \rho H_{\text{eff}}^\dagger) & \text{for}\ k=0\\
        L_k\rho L_k^\dagger & \text{for}\ k\neq0
    \end{matrix}\right.  \label{eq:liouville_split}\, ,
\end{align}
where the effective non-Hermitian  Hamiltonian is \({H_{\text{eff}}=H -\frac{\i}{2}\sum_kL_k^\dagger L_k}\). Trotterizing the evolution in this way is convenient, as it exposes the Kraus operators associated with each map as
\begin{align}
    \e^{\tau \mathcal{L}_0} (\rho)& = \e^{-\i \tau H_{\text{eff}}} \rho \e^{+\i \tau H_{\text{eff}}^\dagger} \, , \label{eq:Heff}\\
    \e^{\tau \mathcal{L}_k}(\rho) & = \sum_{m=0}^\infty \frac{\tau^m}{m!} L_k^m \rho L_k^{\dagger \, m} \, .\label{eq:jumps}
\end{align}
Let us write the initial density matrix as  \(A(0)A(0)^\dagger\). The first map [\eqref{eq:Heff}], generated by the exponential of the non-Hermitian effective Hamiltonian, can be implemented straightforwardly with TDVP as
\begin{equation}
\ket{A(\tau)}_{\text{p}}
=
\exp\left(-\i \tau H_\text{eff} \right) \ket{A(0)} _{\text{p}} 
\, .\label{eq:Heff_evol}
\end{equation}
The jump maps require an extra step, where ancillas are appended to the purification. On the resulting enlarged purification, another non-Hermitian Hamiltonian is identified (Fig.~\ref{fig:schematics}(b)).
Consider the completely positive (but not trace-preserving) evolution
\begin{equation}
\dv{t}\rho = L_k \rho L^\dagger_k \, ,
\end{equation}
and introduce an ancilla living in an auxiliary Hilbert space with Fock basis \(\{ \ket{n}_a \}_{n=0}^\infty
\). Initialize it in the vacuum state. Given a time step \(\tau\), the joint purification--ancilla state can be time evolved as
\begin{equation}
\ket{A(\tau)}_{\text{pa}} = \exp{ \sqrt{\tau}\left( L_k\otimes b^\dagger\right )}\ket{A(0)}_p\otimes\ket{0}_a\ ,
\end{equation}
where $b^\dagger$ is the bosonic creation operator satisfying \(b^\dagger \ket{n}_a = \sqrt{n+1} \ket{n+1}_a\). We then define the non-Hermitian Hamiltonian acting on the joint system as \(H_J^k = \left( L_k\otimes b^\dagger\right )\). 
Expanding the exponential and tracing out the ancilla yields precisely the time step $\tau$ Kraus map in \eqref{eq:jumps}.
In practice, the bosonic ancilla can be truncated to a finite number of levels, the truncated creation operator $b_{\tilde n}^\dagger$ then satisfies \( (b_{\tilde n}^\dagger)^{{\tilde n}+1}\ket{0}_a = 0 \). 
The truncated construction produces the finite Taylor expansion of the exact solution, resulting in a time step error of order \(\order{t^{{\tilde n}+1}}\).\\
It is often not necessary to trotterize every jump operator in separate layers: Consider the evolution
\begin{equation}
\dv{t}\rho
=
\sum_{\mu=1}^m L_\mu \rho L_\mu^\dagger .
\end{equation}
and assume that all jump operators commute as \({\comm{L_\mu}{L_\nu}=0}\). 
We can then write the joint purification--ancilla state evolution as 
\begin{equation}
\ket{A(\tau)}_{\text{pa}}
=
\exp\left(\sqrt{\tau}\sum_{\mu=1}^m L_\mu \otimes b_\mu^\dagger \right) \ket{A(0)} _{\text{p}} \otimes \ket{0}^{\otimes m}_{\text{a}}
\, ,\label{eq:append_ancillas}
\end{equation}
with an ancilla for each jump operator in the set, defining the non-Hermitian Hamiltonian ${H_J = \sum_{\mu=1}^m L_\mu \otimes b_\mu^\dagger}$.
If the Lindbladian contains \(l\) commuting sets of jump operators, the map can be trotterized in \((l+1)\) maps: one for \(H_\text{eff}\) and one for each of the \(l\) jump operator sets \(H_J^{(1)}, \ldots, H_J^{(l)}\).
As examples, a Lindbladian with local noise, or a Lindbladian with a single collective jump, have both \(l=1\).
Using a second-order Suzuki-Trotter decomposition~\cite{suzuki_generalized_1976, suzuki_decomposition_1985}, for \(l=1\) our TDVP algorithm for LPDOs evolves a purification as ${\ket{A(t+\tau)}_{pa} = \e^{-\i\frac{\tau}{2}H_\text{eff}}\e^{\sqrt{\tau}H_J}\e^{-\i\frac{\tau}{2}H_\text{eff}}\ket{A(t)}_{pa}}$ with error of order \(\mathcal{O}(\tau^3)\). This is done by solving sequentially the equations $\partial_t{\ket{A}}_{pa} = -\mathrm{i}\mathcal{P}_{T_{\ket{A}}}H_\text{eff}\ket{A}_{pa}$ and $\partial_t{\ket{A}}_{pa} = \mathcal{P}_{T_{\ket{A}}}H_J\ket{A}_{pa}$ (see Fig.~\ref{fig:schematics} (b)).
For \(l> 1\), this decomposition generalizes naturally.
The ancillas appended at each jump step will increase the Kraus dimension at each tensor of \(A\) where they are applied, requiring truncation. 
We apply the standard SVD truncation to the Kraus legs, leaving open the possibility of optimizing the unitary gauge freedom on the ancillary sites \cite{Hauschild_Leviatan_Bardarson_Altman_Zaletel_Pollmann_2018, muller2024enablinglargedepthsimulationnoisy, kztw-ywxr}.
The two-site LP-TDVP algorithm is presented in Alg.~\ref{alg:2TDVP}.
Note that, contrary to other time-evolution methods, if instead we use a one-site TDVP then energy conservation is guaranteed for unitary evolution.\\
The trotterization presented in \eqref{eq:Heff} and \eqref{eq:jumps} has another benefit which can be useful also in LP-TEBD. 
The Kraus map associated with the jumps can easily be reduced analytically when the jump operators act on few bodies. 
Take for instance \(L_k = \sqrt{2\gamma}\sigma_-\), which we will encounter in one of the following models. 
Given that \(L_k^m=0\) for all \(m\ge2\), the jump map in \eqref{eq:jumps} can be exactly represented with only two Kraus operators \(\left \{ I,\sqrt{2 \gamma \tau} \sigma_- \right \}\), with no numerical decomposition needed to obtain the local gate.\\
In the following sections, we apply the LP-TDVP protocol to different models and we demonstrate its functioning both in transient and long time regimes, and both for local and long-range dissipators.\\

\begin{figure}[t]
    \centering
    \includegraphics[width=\linewidth]{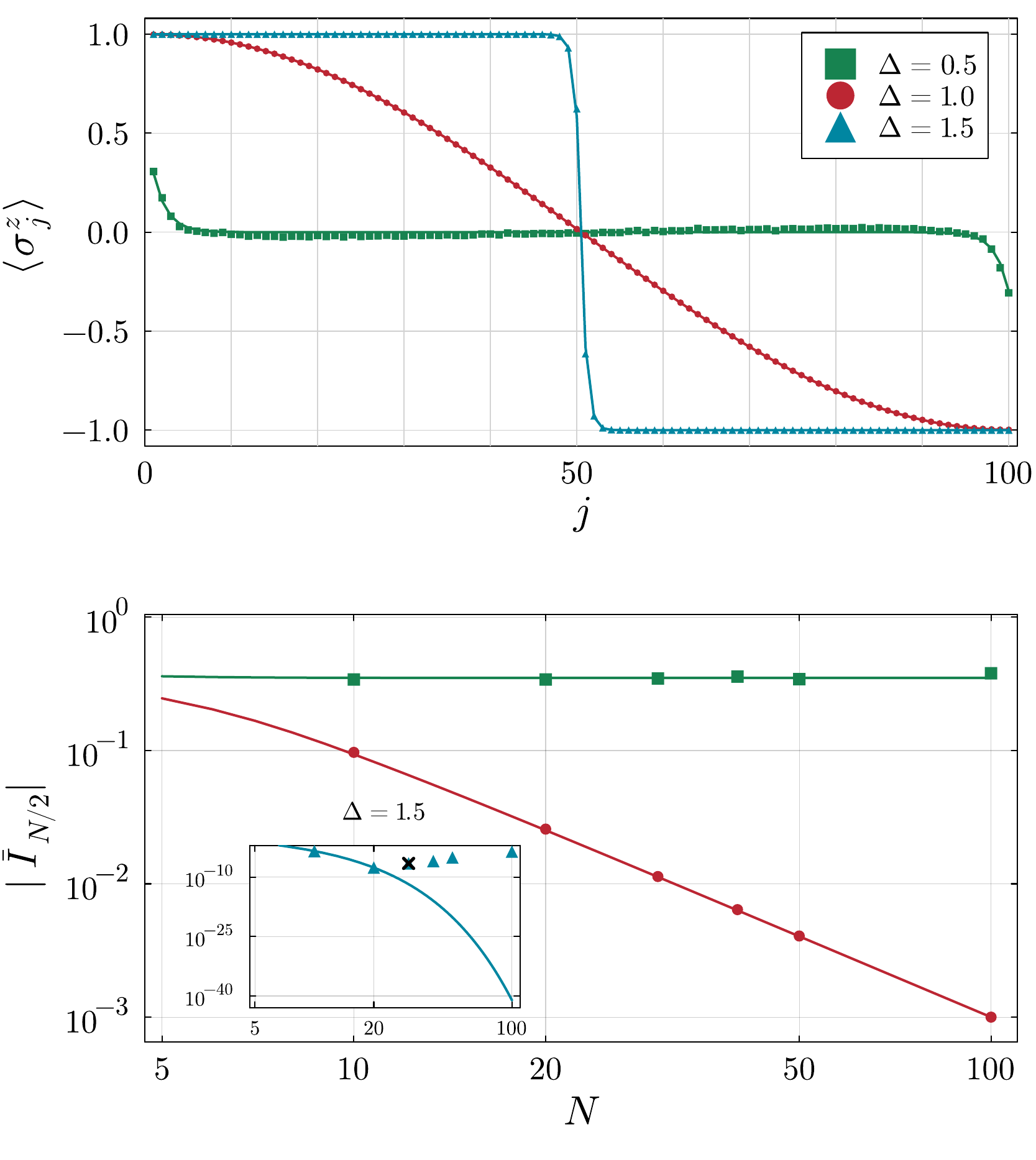}
    \caption{Magnetization profile $\langle\sigma^z_j\rangle$ and time-averaged spin-current at the midpoint $\bar{I}_{\frac{N}{2}}$ of the $N$-site boundary driven XXZ chain, obtained after a long time evolution through LP-TDVP. Here \(\gamma = 1\) for all values of \(\Delta\). The numerical results on the final state obtained with LP-TDVP (dots) are in good agreement with the exact steady state solution (lines) \cite{PhysRevLett.107.137201}. For \(\Delta = 1.5\), the large-\(N\) current becomes exponentially small with the system size and lies below the resolution of these simulations (see inset). However, we find a maximum magnitude of \(\bar{I}_{\frac{N}{2}} \leq 5.2\cdot 10^{-4}\) across the tested values of \(N\). Crosses indicate opposite signs.}
    \label{fig:XXZ}
\end{figure}

\paragraph{Boundary-driven XXZ chain.---} Firstly we consider a $N$-site boundary-driven XXZ spin chain, which was successfully used in Ref. \onlinecite{werner2016positive} to test LP-TEBD. The Lindbladian is defined by
\begin{align}
    H &= \sum_{i=1}^{N-1} \left ( \sigma^x_{i} \sigma^x_{i+1} + \sigma^y_{i} \sigma^y_{i+1} + \Delta\sigma^z_{i} \sigma^z_{i+1} \right )\, , \\
    L_1 &= \sqrt{2 \gamma} \sigma^+_{1}\, , \\
    L_N &= \sqrt{2 \gamma} \sigma^-_{N} \, .
\end{align}
Interestingly, this model admits an exact purification for its steady-state as an MPO \cite{PhysRevLett.107.137201}, allowing us to compare our results with both analytical solutions and the reported LP-TEBD results from Ref.~\onlinecite{werner2016positive}. 
Using our LP-TDVP algorithm we look for the steady state by converging the observables of interest, namely the magnetization profile $\{\langle\sigma^z_j\rangle\}_{j=1}^N$ and the spin-current at the midpoint ${I_{N/2} = \i \left( \sigma^+_{\lfloor N/2\rfloor}\sigma^{-}_{\lfloor N/2\rfloor +1} - \sigma^{-}_{\lfloor N/2\rfloor}\sigma^{+}_{\lfloor N/2\rfloor +1}\right)}$ time-averaged over a short window.
Figure~\ref{fig:XXZ} shows these observables for $\Delta\in\{0.5,\ 1.0,\ 1.5\}$ and $\gamma = 1.0$, in very good agreement with the exact solution. Comparing with the LP-TEBD results  reported in Ref.~\onlinecite{werner2016positive}, we note considerably lower errors using LP-TDVP: For \(\Delta=0.5\), the RMS error of the current decreased from \(15.1\%\) to \(2.3 \%\), and from \(10.8\%\) to \(1.9 \%\) for \(\Delta=1.0\).
In the End Matter (Table~\ref{tab:xxz_parameters}) we report the initial (pure and product) states used for each \(\Delta\), along with the maximum bond and Kraus dimensions reached.\\

The next two applications will show further strengths of LP-TDVP, among which are its ability to tackle long--range dissipators (collective decay and dephasing respectively, which are not accessible with the current LP-TEBD approach) and easier access to fidelities (with applications to quantum metrology).\\

{\emph{Paired--detuning collective--decay model.---}} 
We next consider a collective decay channel coupling all $N$ spins.
An even number $N$ of spin-$1/2$ particles is subject to a uniform coherent drive, opposite detunings within each adjacent pair, and a single collective decay channel
\begin{align}
    H &= \frac{\Omega}{2}\sum_{i=1}^{N}\sigma_i^x
    + \frac{1}{2}\sum_{a=1}^{N/2}\Delta_a
      \left(\sigma_{2a-1}^z-\sigma_{2a}^z\right),\\
    L &= \sqrt{\frac{\gamma}{N}}\sum_{i=1}^{N}\sigma_i^-.
\end{align}
This form of collective decay arises in a symmetric bidirectional waveguide when the spin separations are integer multiples of the wavelength \cite{PhysRevA.91.042116}. It can also be engineered in cavity QED \cite{qdh9-2pc7}.
As shown in Ref. \onlinecite{PhysRevA.91.042116}, for pairwise distinct positive detuning magnitudes $\Delta_a$ the model has a unique pure steady state
$\rho_{\mathrm{ss}}=\ket{\Psi_{\mathrm{ss}}}\bra{\Psi_{\mathrm{ss}}}$
that factorizes into dimers
\begin{align}
    \ket{\Psi_{\mathrm{ss}}}
    &= \bigotimes_{a=1}^{N/2}\ket{D_a} \, ,\\
    \ket{D_a}
    &= \frac{\sqrt{2}\Delta_a\ket{\downarrow\downarrow}
      -\Omega\ket{S}}
      {\sqrt{2\Delta_a^2+\Omega^2}} \, ,\\
    \ket{S}
    &= \frac{\ket{\uparrow\downarrow}
      -\ket{\downarrow\uparrow}}{\sqrt{2}} \, .
\end{align}
\begin{figure}
    \centering
    \includegraphics[width=\linewidth]{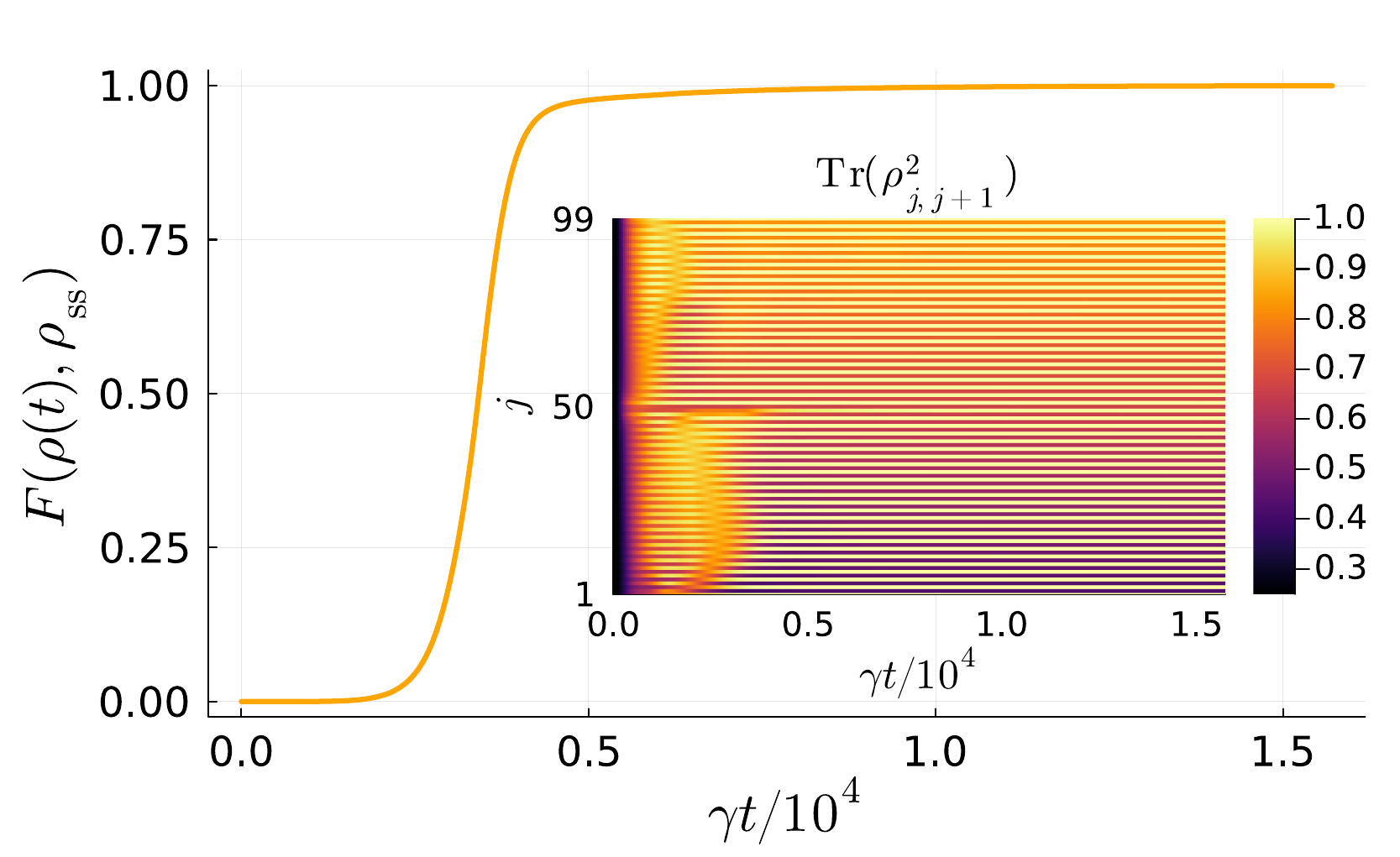}
    \caption{Steady state search of the paired-detuning collective-decay model. Starting with the fully mixed state, we keep a fixed, low bond dimenson \(D=3\) and we perform a long time evolution. In the main panel we see the fidelity with the exact steady state approaching \(1\). In the inset, we plot the purity of the reduced density matrix of adjacent spins \(\text{Tr}\{\rho_{\text{\(i\),\(i+1\)}}^2\}\). As the state approaches the fixed point, we can clearly see the formation of pure dimers.}
    \label{fig:PDCD_fidelity}
\end{figure}
For this steady state search problem, we start with the fully mixed state and, instead of following the physical dynamics, we keep a fixed, low bond dimension \(D=3\). 
In Fig.~\ref{fig:PDCD_fidelity} we can see the squared Uhlmann fidelity of our ansatz with the target state \(F(\rho(t),\rho_{ss})\), reaching at the end an infidelity \(1-F\) of about \(2.4 \cdot 10^{-4}\). In the inset, we also see the formation of pure dimers.\\

{\emph{Metrology.---}} As a quantum metrological application, we now consider the noisy encoding of an unknown parameter \(\theta\) in a GHZ state. It is well known that a unitary encoding of a parameter in such an initial state can lead to a favorable quantum Fisher information (QFI) scaling in the number of probes, but this advantage is very fragile to noise \cite{PhysRevLett.79.3865, lantano2026robustness}. This can be seen, for instance, by considering an encoding subject to collective dephasing as
\begin{align}
    H &= \frac{\theta}{2}\sum_{i=1}^{N}\sigma_i^z \, ,\\
    L &= \sqrt{\gamma}
      \sum_{i=1}^{N}\sigma^z_i \, .
\end{align}
This setting is particularly suitable for our purification-based strategy, which in this case gives considerably easier access to the fidelity compared to an MPO ansatz. Starting with the pure GHZ, state \({\rho(0)=\ketbra{\text{GHZ}}}\), the jump layer in LP-TDVP will apply the ancillas repeatedly on the same tensor, resulting in a small overlap matrix \(M =A_{\theta}^\dagger A_{\theta + \delta\theta}\). The squared fidelity  \(F(\rho_\theta(t), \rho_{\theta+\delta \theta}(t))\) between states evolved at $\theta$ and $\theta + \delta\theta$ is efficiently obtained as \(\norm{M}_1^2\).
This allows to determine how much the GHZ state can distinguish small perturbations of \(\theta\).

\begin{figure}
    \centering
    \includegraphics[width=\linewidth]{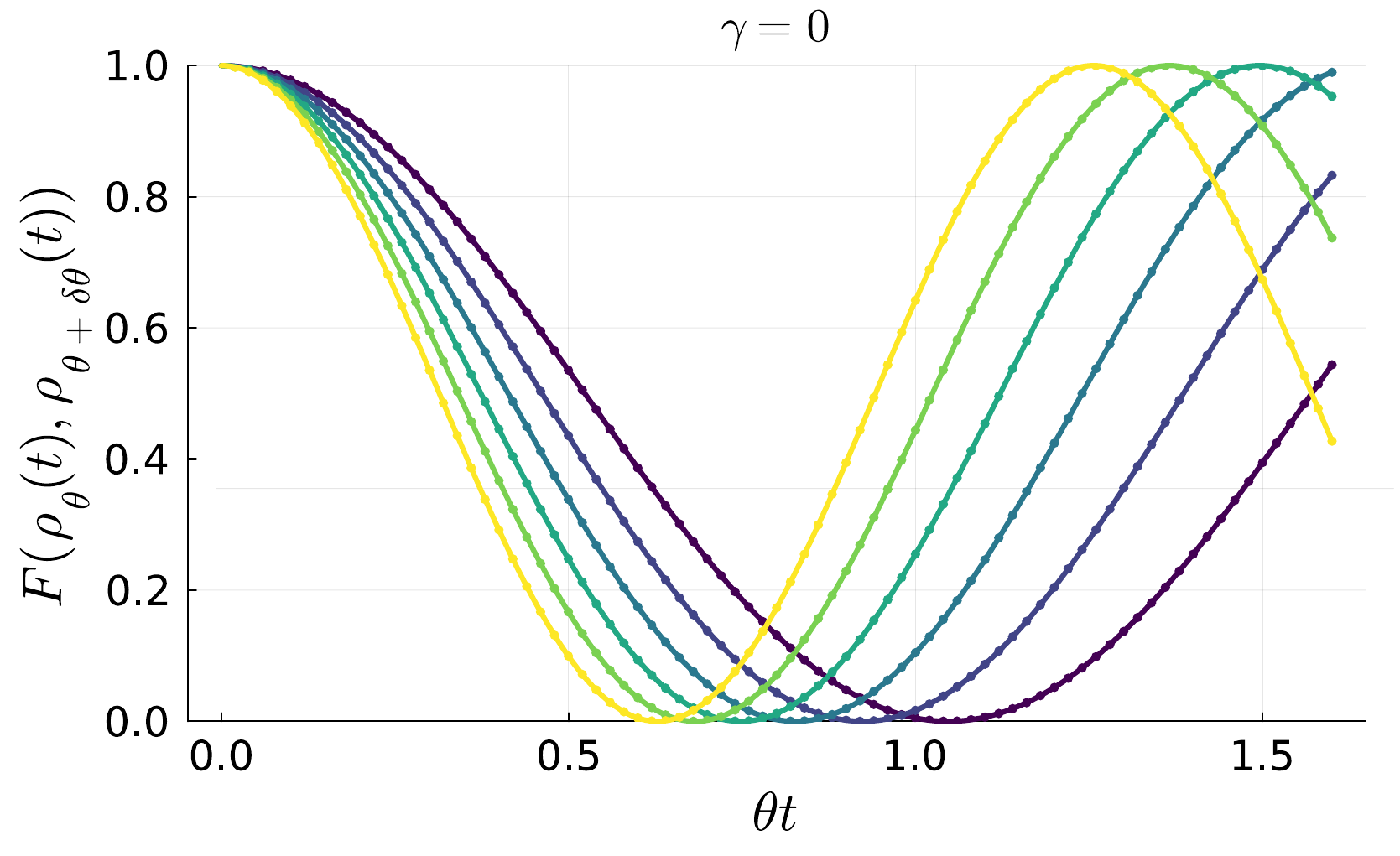}\\
    \includegraphics[width=\linewidth]{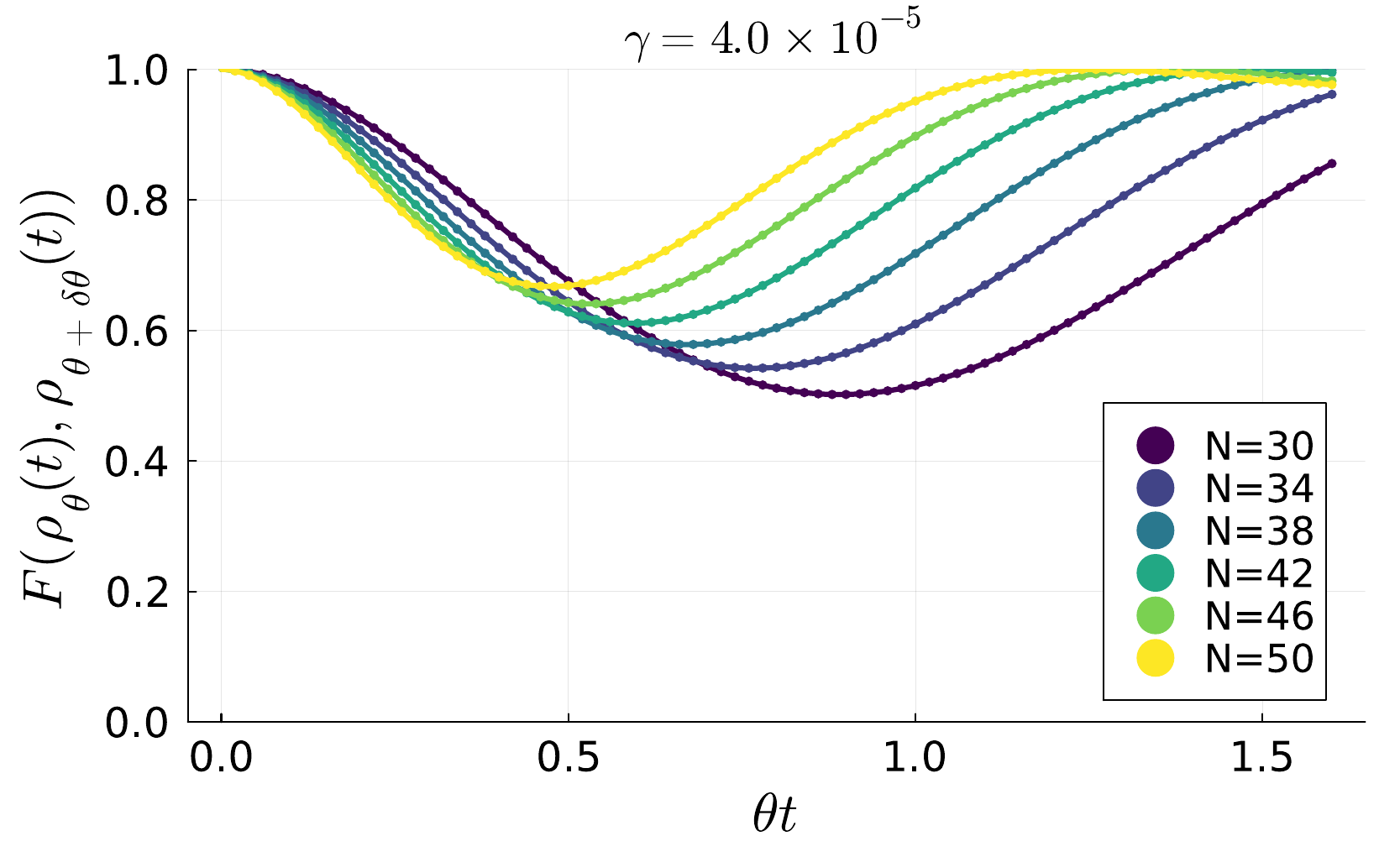}
    \caption{Fidelity of GHZ states evolved with encoding parameters differing by \(\delta\theta = 0.02\) (\(\theta = 0.2\)). In the top panel, the encoding is completely unitary. In the bottom panel, collective dephasing is switched on with a small \(\gamma = 4\cdot10^{-5}\). The numerical estimation of the fidelity through LP--TDVP (dots) shows an excellent agreement with the exact value (continuous lines).}
    \label{fig:GHZnoise}
\end{figure}

In Fig.~\ref{fig:GHZnoise}, we compare the fidelity obtained as such with the analytical expression given by \(F(t) = 1 - \e^{-4\gamma N^2 t}
\sin[2](\frac{N\,\delta\theta\,t}{2})\)~\cite{Dorner_2012}, showing a perfect agreement. In the End Matter, we discuss an extension of this model for which the analytical form of the fidelity is not readily available, but where LP-TDVP can be used with the same advantages.\\

\paragraph{Discussion.---} We introduced a novel time-dependent variational principle algorithm for locally purified density operators, showing that purifications represented as tensor networks can be efficiently time-evolved also in the presence of long-range interactions.
This bridges the gap left by the locally purified TEBD algorithm, which is well suited for short--range interactions~\cite{werner2016positive}.\\
Having access to the simulation of collective noise channels opens exciting routes in the study of open quantum many-body systems and nonequilibrium steady states, particularly near closing gaps, where competing methods that do not preserve positivity might fail~\cite{cui2015variational} and where interesting metrological properties of the system can emerge~\cite{PRXQuantum.3.010354}.\\
Many open questions regarding LPDOs are still open, particularly concerning the unitary gauge freedom of the ancillary space. 
Currently known optimization schemes try to disentangle the ancillas, although often leaving the state with suboptimal bond and Kraus dimensions~\cite{Hauschild_Leviatan_Bardarson_Altman_Zaletel_Pollmann_2018, muller2024enablinglargedepthsimulationnoisy, kztw-ywxr, yang2026gaugedoptimizationlocallypurified, jamadagni2026disentanglersjlalgorithmsapplications}. 
Naturally, it would be of interest to apply these schemes to TDVP-evolved purifications, possibly making use of the greater freedom in the positioning of the ancillas that LP-TDVP offers with respect to LP-TEBD. Another direction for future work would be to employ the bond expansion methods for one-site TDVP to our LP-TDVP~\cite{yang_time-dependent_2020, dunnett_efficient_2021, li_time-dependent_2024}.
The extension of the LP-TDVP approach to purifications represented by tree tensor networks would also allow the study of two-dimensional open systems~\cite{murg_simulating_2010, sulz_numerical_2024, krinitsin_time_2025, bauernfeind_time_2020, PhysRevLett.128.040501}.\\

\begin{acknowledgments}
{\em Acknowledgments.---} We thank G. Di Meglio for helpful discussions. 
This work was supported by the EU project C-QuENS (grant no. 101135359), the BMBF via project PhoQuant (Grant No.~13N16110), the Volkswagen Foundation (Grant No.~0200187), the state of Baden-W{\" u}rttemberg through bwHPC and the German Research Foundation (DFG) through Grant No.~INST 40/575-1 FUGG (JUSTUS 2 cluster).
We acknowledge the use of ITensor for the tensor networks simulations \cite{itensor}.\\
\end{acknowledgments}

\paragraph{Data availability.---} A Github repository containing a Julia implementation of LP-TDVP will be made available.\\

\appendix
\newpage

\section{End Matter}

\paragraph{Two-site LP-TDVP Algorithm.---}
\begin{figure}[t]
\begin{minipage}{\linewidth}
\begin{algorithm}[H]
\caption{Two-site TDVP algorithm for LPDOs based on a second-order Trotterization of the Lindbladian. The \textsc{TwositeTdvpSweep} function is presented in Algorithm~\ref{alg:2TDVPsweeps}.}\label{alg:2TDVP}
\begin{algorithmic}[1]
\Input Purification $A$, effective Hamiltonian $H_\text{eff}$ and its environment $F_\text{eff}$, jump Hamiltonian $H_J$ and its environment $F_J$, ancillas positions and Hilbert spaces $\text{ancilla}$, timestep $\tau$, simulation time $t_f$, and a keyword argument to switch on Kraus leg truncation compresss.
\Require{$A$ is right-canonical.}
\Procedure{RunTDVP}{$\tau$, $t_f$, $A$, $H_\text{eff}$, $H_J$, ancilla, $F_\text{eff}$, $F_J$, compresss}
\State $A, F_\text{eff}, F_J\leftarrow$ \Call{TwositeTdvpSweep}{$\tau/2$,$ A$, $H_\text{eff}$, $H_J$, ancilla, $F_\text{eff}$,$ F_J$} \Comment Half timestep evolution
\State $A, F_J, F_\text{eff}\leftarrow$ \Call{TwositeTdvpSweep}{$\mathrm{i}\sqrt{\tau}$, $A$, $H_J$, $H_\text{eff}$, \texttt{nothing}, $F_J$, $F_\text{eff}$} \Comment Full timestep evolution
\ForAll{$n\in\{1, \ldots, \lfloor t_f/\tau\rfloor-1\}$}
\State $A, F_\text{eff}, F_J\leftarrow$ \Call{TwositeTdvpSweep}{$\tau$, $A$, $H_\text{eff}$, $H_J$, ancilla, $F_\text{eff}$, $F_J$,  compress=\true}
\State $A, F_J, F_\text{eff}\leftarrow$ \Call{TwositeTdvpSweep}{$\mathrm{i}\sqrt{\tau}$, $A$, $H_J$, $H_\text{eff}$, \texttt{nothing}, $F_J$, $F_\text{eff}$}
\EndFor
\State $A, F_\text{eff}, \_ \leftarrow$ \Call{TwositeTdvpSweep}{$\tau/2$, $A$, $H_\text{eff}$, \texttt{nothing}, \texttt{nothing}, $F_\text{eff}$, \texttt{nothing}, compress=\true} \Comment Half timestep evolution

\Return $A, F_\text{eff}, F_J$
\EndProcedure
\end{algorithmic}
\end{algorithm}
\end{minipage}
\end{figure}

\begin{figure*}[t]
\begin{minipage}{\linewidth}
\begin{algorithm}[H]
\caption{Two-site TDVP sweeps used in Algorithm~\ref{alg:2TDVP}.}\label{alg:2TDVPsweeps}
\begin{algorithmic}[1]
\Function{TwositeTdvpSweep}{$\tau$, $A$, $H_A$, $H_B$, ancilla, $F_A$, $F_B$, compress=\false}
\State $N\leftarrow \text{\textsc{Length}}(A)$
\ForAll {$k\in\{1,\ldots, N-2\}$} \Comment Left-to-right sweep
\If{compress}
\State $S, V \leftarrow \Call{KrausSvd}{A[k]}$ \Comment Kraus and ancillas legs truncation
\State $A[k] \leftarrow S\cdot V$
\EndIf
\State $A_C \leftarrow A[k]\cdot A[k+1]$
\State $H \leftarrow F_A[k-1]\cdot H_A[k]\cdot H_A[k+1]\cdot F_A[k+2]$ \Comment Local two-site Hamiltonian
\State $A_C \leftarrow$ \Call{Exponentiate}{$-\mathrm{i}H \frac{\tau}{2}$} $A_C$ \Comment Forward two-site evolution
\State $U, S, V \leftarrow$ \Call{Svd}{$A_C$}
\State $A[k] \leftarrow U$
\State $A[k+1]\leftarrow S\cdot V$
\State $F_A\leftarrow$  \Call{UpdateEnvironmentLeft}{$F_A$, $A$, $H_A$}
\State $H \leftarrow F_A[k]\cdot H_A[k+1]\cdot F_A[k+2]$ \Comment Local one-site Hamiltonian
\State $A[k+1] \leftarrow$ \Call{Exponentiate}{$+\mathrm{i}H \frac{\tau}{2}$}$A[k+1]$ \Comment Backward one-site evolution 
\EndFor
\If{compress}
\State $S, V \leftarrow$ \Call{KrausSvd}{$A[N-1]$}
\State $A[N-1] \leftarrow S\cdot V$
\EndIf
\State $A_C \leftarrow A[N-1]\cdot A[N]$
\If{compress}
\State $S, V \leftarrow$ \Call{KrausSvd}{$A_C$} \Comment Here, the Kraus truncation singles out legs from $A[N]$
\State $A_C \leftarrow S\cdot V$
\EndIf
\State $H \leftarrow F_A[N-2]\cdot H_A[N-1]\cdot H_A[N]$
\State $A_C \leftarrow$ \Call{Exponentiate}{$-\mathrm{i}H \tau$} $A_C$ \Comment Full step: both half steps combined
\State $U, S, V \leftarrow$ \Call{Svd}{$A_C$}
\State $A[N-1] \leftarrow U\cdot S$
\State $A[N]\leftarrow V$
\If{!\Call{isnothing}{ancilla}}
\State $A \leftarrow$ \Call{AppendAncillas}{$A$, ancilla} \Comment Append ancillas as in \eqref{eq:append_ancillas}
\EndIf
\State $F_A\leftarrow$ \Call{UpdateEnvironmentRight}{$F_A$, $A$, $H_A$}
\If{!\Call{isnothing}{$H_B$}} \Comment The environment of the next ``layer'' $F_B$ is constructed during the right-to-left $H_A$ sweep
\State $F_B\leftarrow$  \Call{UpdateEnvironmentRight}{$F_B$, $A$, $H_B$} 
\EndIf
\If{$N>2$}
\State $H \leftarrow F_A[N-2]\cdot H_A[N-1]\cdot F_A[N]$
\State $A[N-1] \leftarrow$ \Call{Exponentiate}{$+\mathrm{i}H \frac{\tau}{2}$} $A[N-1]$
\EndIf
\ForAll {$k\in\{N-2,\ldots, 1\}$} \Comment Right-to-left sweep
\State $A_C \leftarrow A[k]\cdot A[k+1]$
\State $H \leftarrow F_A[k-1]\cdot H_A[k]\cdot H_A[k+1]\cdot F_A[k+2]$ 
\State $A_C \leftarrow$ \Call{Exponentiate}{$-\mathrm{i}H \frac{\tau}{2}$}$A_C$
\State $U, S, V \leftarrow$ \Call{Svd}{$A_C$}
\State $A[k] \leftarrow U\cdot S$
\State $A[k+1]\leftarrow V$
\State $F_A\leftarrow$  \Call{UpdateEnvironmentRight}{$F_A$, $A$, $H_A$}
\If{!\Call{isnothing}{$H_B$}}
\State $F_B\leftarrow$  \Call{UpdateEnvironmentRight}{$F_B$, $A$, $H_B$}
\EndIf
\If{$k>1$}
\State $H \leftarrow F_A[k-1]\cdot H_A[k]\cdot F_A[k+1]$
\State $A[k] \leftarrow$ \Call{Exponentiate}{$+\mathrm{i}H \frac{\tau}{2}$}$A[k]$
\EndIf
\EndFor

\Return $A$, $F_A$, $F_B$
\EndFunction
\end{algorithmic}
\end{algorithm}
\end{minipage}
\end{figure*}

Algorithm~\ref{alg:2TDVP} presents a two-site TDVP algorithm for LPDOs (LP-TDVP) based on a second-order Trotterization of the Lindbladian introduced in \eqref{eq:liouville_split}. 
For the sake of legibility we restrict ourselves to the case for which there is only one set of commuting jump operators.  
\textsc{UpdateEnvironmentLeft} and \textsc{UpdateEnvironmentRight} are defined as in the standard TDVP algorithm~\cite{paeckel_time-evolution_2019}, and within one sweep only the environment for the next map needs to be updated. 
\textsc{KrausSvd} is a singular value decomposition across the bi-partition between the Kraus \& ancilla legs and all the other remaining legs.\\

\paragraph{Nomenclature.---} 
The literature on locally purified density operators can be confusing, as different and sometimes mutually exclusive choices of names for this ansatz have been proposed. In this paper, we adopt the convention that an LPDO is a density matrix obtained by the (uncontracted) product of the MPO \(A\) with its Hermitian conjugate \(\rho =AA^\dagger\). For \(A\) itself we reserve the name of purification, in continuity with its quantum information--theoretical role. Ref.~\onlinecite[Table 1]{muller2024enablinglargedepthsimulationnoisy}, has a compendium of the names used for LPDOs in the literature.\\

\paragraph{XXZ strategy.---}
In Table \ref{tab:xxz_parameters}, we report the initial magnetization profile (using a pure product state) and the maximum bond and Kraus dimensions reached during the evolution for \(N = 100\). The strategy employed was to increase the bond dimension in steps, keeping the bond dimension fixed in between to reach longer physical times. We report the empirical finding that the best results were obtained by imposing the Kraus dimension cap such that \(\text{max}(K) \leq \text{max}(D)\).

\newcommand{\magprofile}[2]{%
    \begin{tikzpicture}[
        x=2.0cm, y=0.28cm,
        baseline=(current bounding box.center)
    ]
        \draw[gray!50, thin] (0,-1) -- (0,1);
        \draw[gray!50, dashed, thin] (0,0) -- (1,0);
        \node[left, font=\tiny] at (0,1) {$1$};
        \node[left, font=\tiny] at (0,-1) {$-1$};
        \draw[#1, thick] #2;
    \end{tikzpicture}%
}

\begin{table}[h]
    \centering
    \begin{tabular}{cccc}
        \toprule
        $\Delta$ & $\langle\sigma_j^z\rangle_{t=0}$
        & $D_{\max}$ & $K_{\max}$ \\
        \midrule
        $0.5$ &
        \magprofile{green!50!black}{(0,0)--(1,0)}
        & $120$ & $120$ \\[3pt]
        $1.0$ &
        \magprofile{red!80!black}{(0,0.99)--(1,-0.99)}
        & $2$ & $3$ \\[3pt]
        $1.5$ &
        \magprofile{cyan!70!black}{(0,1)--(0.5,1)
        --(0.5,-1)--(1,-1)}
        & $38$ & $30$ \\
        \bottomrule
    \end{tabular}
    \caption{Initial magnetization profiles and maximum
    bond and Kraus dimensions reached during the
    evolution for $N=100$.}
    \label{tab:xxz_parameters}
\end{table}

\begin{figure}
    \centering
    \includegraphics[width=\linewidth]{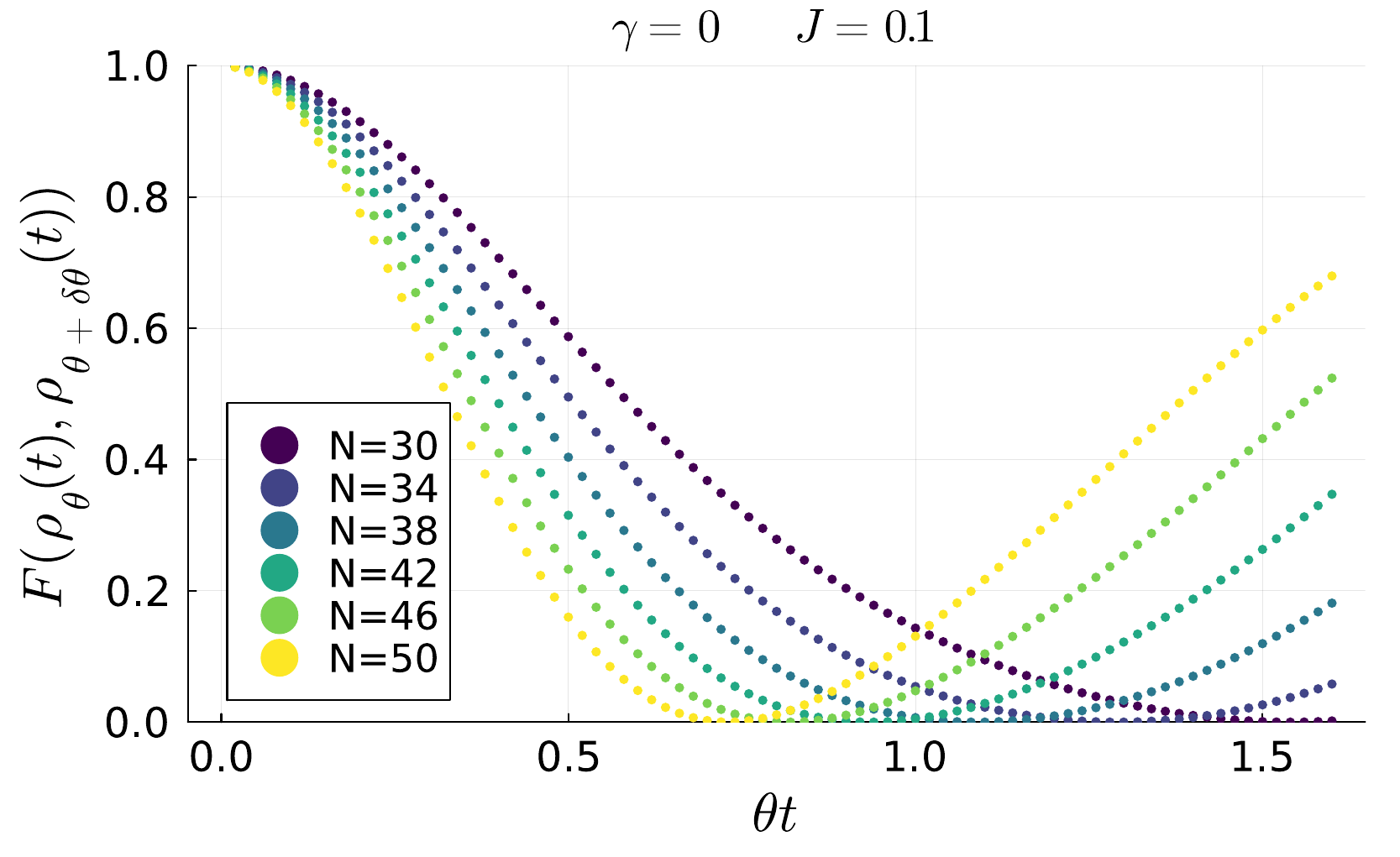}\\
    \includegraphics[width=\linewidth]{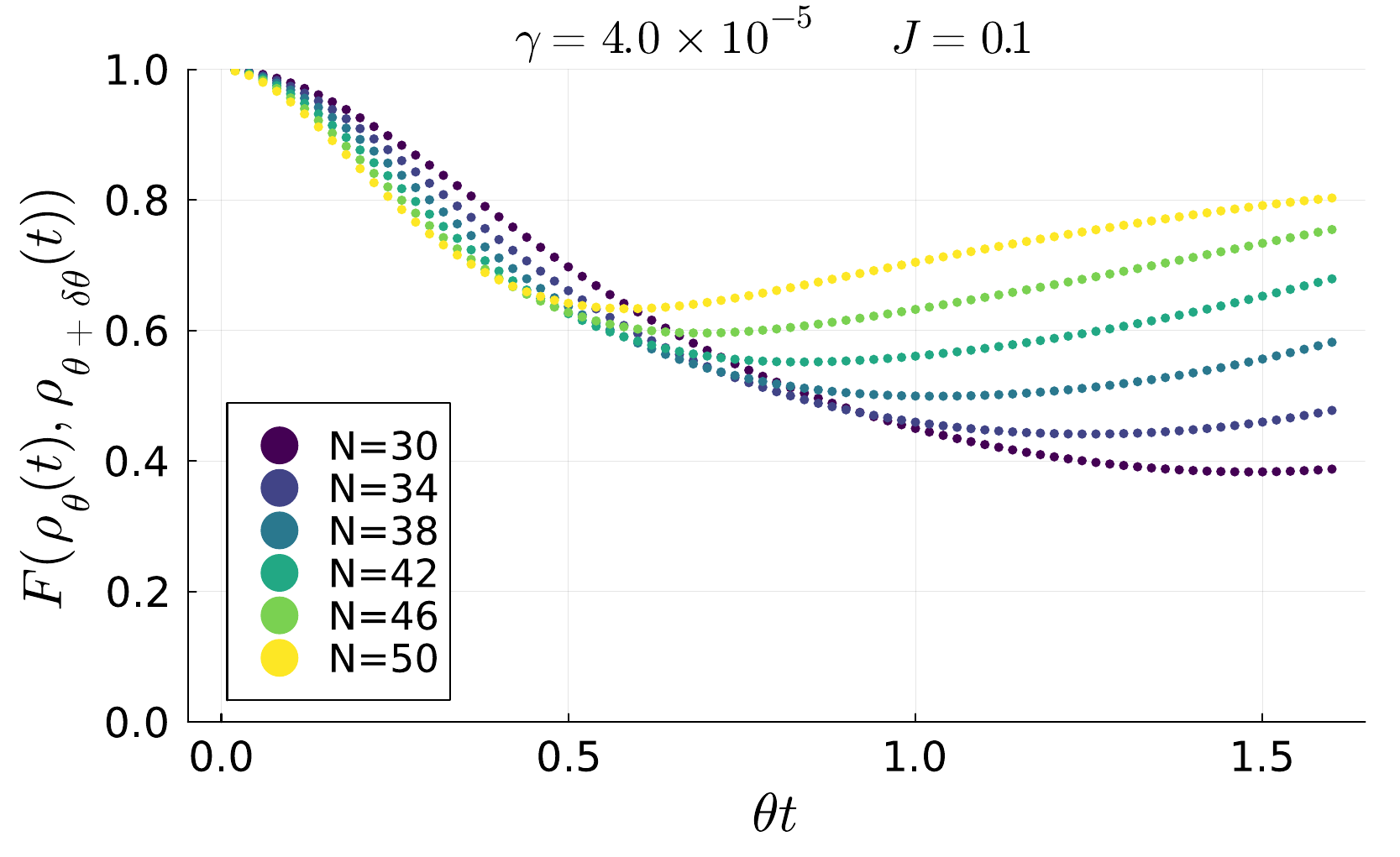}
    \caption{GHZ state undergoing noiseless (top) and noisy (bottom) encoding with the same parameters as in Fig.~\ref{fig:GHZnoise}, with an extra \(XX\) nearest--neighbor interaction controlled by \(J\). Small bond and Kraus dimensions \(D = K = 64\) were sufficient and the fidelity was efficiently found thanks to the small size of the overlap matrix \(M =A_{\theta}^\dagger A_{\theta + \delta\theta}\).}
    \label{fig:GHZnoise_interacting}
\end{figure}

\paragraph{Noisy, interacting encoding .---}
The noisy encoding showed in the main text had an analytical benchmark, which is obtainable thanks to the restricted subspace in which the GHZ state lives throughout the evolution. Let us now consider an interacting Hamiltonian model, so that this property is lost and analytical calculation of the fidelity is not as accessible: 
\begin{align}
    H &= \frac{\theta}{2}\sum_{i=1}^{N}\sigma_i^z + J \sum_{i=1}^{N-1}\sigma_i^x\sigma_{i+1}^x \, ,\\
    L &= \sqrt{\gamma}
      \sum_{i=1}^{N}\sigma^z_i \, .
\end{align}
In Fig. \ref{fig:GHZnoise_interacting}, the GHZ state undergoes both noiseless and noisy parameter encodings with the extra nearest neighbor interacting term. While the rank of the state grows with respect to the noninteracting case, bond and Kraus dimensions \(D = K = 64\) were sufficient for all values of \(N\).

\begin{thebibliography}{50}%
\makeatletter
\providecommand \@ifxundefined [1]{%
 \@ifx{#1\undefined}
}%
\providecommand \@ifnum [1]{%
 \ifnum #1\expandafter \@firstoftwo
 \else \expandafter \@secondoftwo
 \fi
}%
\providecommand \@ifx [1]{%
 \ifx #1\expandafter \@firstoftwo
 \else \expandafter \@secondoftwo
 \fi
}%
\providecommand \natexlab [1]{#1}%
\providecommand \enquote  [1]{``#1''}%
\providecommand \bibnamefont  [1]{#1}%
\providecommand \bibfnamefont [1]{#1}%
\providecommand \citenamefont [1]{#1}%
\providecommand \href@noop [0]{\@secondoftwo}%
\providecommand \href [0]{\begingroup \@sanitize@url \@href}%
\providecommand \@href[1]{\@@startlink{#1}\@@href}%
\providecommand \@@href[1]{\endgroup#1\@@endlink}%
\providecommand \@sanitize@url [0]{\catcode `\\12\catcode `\$12\catcode `\&12\catcode `\#12\catcode `\^12\catcode `\_12\catcode `\%12\relax}%
\providecommand \@@startlink[1]{}%
\providecommand \@@endlink[0]{}%
\providecommand \url  [0]{\begingroup\@sanitize@url \@url }%
\providecommand \@url [1]{\endgroup\@href {#1}{\urlprefix }}%
\providecommand \urlprefix  [0]{URL }%
\providecommand \Eprint [0]{\href }%
\providecommand \doibase [0]{https://doi.org/}%
\providecommand \selectlanguage [0]{\@gobble}%
\providecommand \bibinfo  [0]{\@secondoftwo}%
\providecommand \bibfield  [0]{\@secondoftwo}%
\providecommand \translation [1]{[#1]}%
\providecommand \BibitemOpen [0]{}%
\providecommand \bibitemStop [0]{}%
\providecommand \bibitemNoStop [0]{.\EOS\space}%
\providecommand \EOS [0]{\spacefactor3000\relax}%
\providecommand \BibitemShut  [1]{\csname bibitem#1\endcsname}%
\let\auto@bib@innerbib\@empty
\bibitem [{\citenamefont {White}(1992)}]{white_density_1992}%
  \BibitemOpen
  \bibfield  {author} {\bibinfo {author} {\bibfnamefont {S.~R.}\ \bibnamefont {White}},\ }\bibfield  {title} {\bibinfo {title} {Density matrix formulation for quantum renormalization groups},\ }\href {https://doi.org/10.1103/PhysRevLett.69.2863} {\bibfield  {journal} {\bibinfo  {journal} {Phys. Rev. Lett.}\ }\textbf {\bibinfo {volume} {69}},\ \bibinfo {pages} {2863} (\bibinfo {year} {1992})}\BibitemShut {NoStop}%
\bibitem [{\citenamefont {Östlund}\ and\ \citenamefont {Rommer}(1995)}]{ostlund_thermodynamic_1995}%
  \BibitemOpen
  \bibfield  {author} {\bibinfo {author} {\bibfnamefont {S.}~\bibnamefont {Östlund}}\ and\ \bibinfo {author} {\bibfnamefont {S.}~\bibnamefont {Rommer}},\ }\bibfield  {title} {\bibinfo {title} {Thermodynamic {Limit} of {Density} {Matrix} {Renormalization}},\ }\href {https://doi.org/10.1103/PhysRevLett.75.3537} {\bibfield  {journal} {\bibinfo  {journal} {Phys. Rev. Lett.}\ }\textbf {\bibinfo {volume} {75}},\ \bibinfo {pages} {3537} (\bibinfo {year} {1995})}\BibitemShut {NoStop}%
\bibitem [{\citenamefont {Rommer}\ and\ \citenamefont {\"Ostlund}(1997)}]{OstlundPRB1997}%
  \BibitemOpen
  \bibfield  {author} {\bibinfo {author} {\bibfnamefont {S.}~\bibnamefont {Rommer}}\ and\ \bibinfo {author} {\bibfnamefont {S.}~\bibnamefont {\"Ostlund}},\ }\bibfield  {title} {\bibinfo {title} {Class of ansatz wave functions for one-dimensional spin systems and their relation to the density matrix renormalization group},\ }\href {https://doi.org/10.1103/PhysRevB.55.2164} {\bibfield  {journal} {\bibinfo  {journal} {Phys. Rev. B}\ }\textbf {\bibinfo {volume} {55}},\ \bibinfo {pages} {2164} (\bibinfo {year} {1997})}\BibitemShut {NoStop}%
\bibitem [{\citenamefont {Verstraete}\ \emph {et~al.}(2004)\citenamefont {Verstraete}, \citenamefont {Garc{\'i}a-Ripoll},\ and\ \citenamefont {Cirac}}]{PhysRevLett.93.207204}%
  \BibitemOpen
  \bibfield  {author} {\bibinfo {author} {\bibfnamefont {F.}~\bibnamefont {Verstraete}}, \bibinfo {author} {\bibfnamefont {J.~J.}\ \bibnamefont {Garc{\'i}a-Ripoll}},\ and\ \bibinfo {author} {\bibfnamefont {J.~I.}\ \bibnamefont {Cirac}},\ }\bibfield  {title} {\bibinfo {title} {Matrix product density operators: Simulation of finite-temperature and dissipative systems},\ }\href {https://doi.org/10.1103/PhysRevLett.93.207204} {\bibfield  {journal} {\bibinfo  {journal} {Phys. Rev. Lett.}\ }\textbf {\bibinfo {volume} {93}},\ \bibinfo {pages} {207204} (\bibinfo {year} {2004})}\BibitemShut {NoStop}%
\bibitem [{\citenamefont {Schollwöck}(2011)}]{Schollw_ck_2011}%
  \BibitemOpen
  \bibfield  {author} {\bibinfo {author} {\bibfnamefont {U.}~\bibnamefont {Schollwöck}},\ }\bibfield  {title} {\bibinfo {title} {The density-matrix renormalization group in the age of matrix product states},\ }\href {https://doi.org/10.1016/j.aop.2010.09.012} {\bibfield  {journal} {\bibinfo  {journal} {Annals of Physics}\ }\textbf {\bibinfo {volume} {326}},\ \bibinfo {pages} {96–192} (\bibinfo {year} {2011})}\BibitemShut {NoStop}%
\bibitem [{\citenamefont {Or{\'u}s}(2014)}]{orus_practical_2014}%
  \BibitemOpen
  \bibfield  {author} {\bibinfo {author} {\bibfnamefont {R.}~\bibnamefont {Or{\'u}s}},\ }\bibfield  {title} {\bibinfo {title} {A practical introduction to tensor networks: matrix product states and projected entangled pair states},\ }\href {https://doi.org/10.1016/j.aop.2014.06.013} {\bibfield  {journal} {\bibinfo  {journal} {Annals of Physics}\ }\textbf {\bibinfo {volume} {349}},\ \bibinfo {pages} {117} (\bibinfo {year} {2014})}\BibitemShut {NoStop}%
\bibitem [{\citenamefont {Bridgeman}\ and\ \citenamefont {Chubb}(2017)}]{bridgeman_hand-waving_2017}%
  \BibitemOpen
  \bibfield  {author} {\bibinfo {author} {\bibfnamefont {J.~C.}\ \bibnamefont {Bridgeman}}\ and\ \bibinfo {author} {\bibfnamefont {C.~T.}\ \bibnamefont {Chubb}},\ }\bibfield  {title} {\bibinfo {title} {Hand-waving and interpretive dance: an introductory course on tensor networks},\ }\href {https://doi.org/10.1088/1751-8121/aa6dc3} {\bibfield  {journal} {\bibinfo  {journal} {Journal of Physics A: Mathematical and Theoretical}\ }\textbf {\bibinfo {volume} {50}},\ \bibinfo {pages} {223001} (\bibinfo {year} {2017})}\BibitemShut {NoStop}%
\bibitem [{\citenamefont {Breuer}\ and\ \citenamefont {Petruccione}(2007)}]{breuer_theory_2007}%
  \BibitemOpen
  \bibfield  {author} {\bibinfo {author} {\bibfnamefont {H.-P.}\ \bibnamefont {Breuer}}\ and\ \bibinfo {author} {\bibfnamefont {F.}~\bibnamefont {Petruccione}},\ }\href {https://www.oxfordscholarship.com/view/10.1093/acprof:oso/9780199213900.001.0001/acprof-9780199213900} {\emph {\bibinfo {title} {The theory of open quantum systems}}}\ (\bibinfo  {publisher} {Oxford University Press},\ \bibinfo {year} {2007})\BibitemShut {NoStop}%
\bibitem [{\citenamefont {Rivas}\ and\ \citenamefont {Huelga}(2012)}]{rivas_open_2011}%
  \BibitemOpen
  \bibfield  {author} {\bibinfo {author} {\bibfnamefont {{\'A}.}~\bibnamefont {Rivas}}\ and\ \bibinfo {author} {\bibfnamefont {S.~F.}\ \bibnamefont {Huelga}},\ }\href {https://doi.org/10.1007/978-3-642-23354-8} {\emph {\bibinfo {title} {Open quantum systems: an introduction}}},\ \bibinfo {edition} {1st}\ ed.,\ SpringerBriefs in Physics\ (\bibinfo  {publisher} {Springer Berlin, Heidelberg},\ \bibinfo {address} {Heidelberg},\ \bibinfo {year} {2012})\BibitemShut {NoStop}%
\bibitem [{\citenamefont {Weimer}\ \emph {et~al.}(2021)\citenamefont {Weimer}, \citenamefont {Kshetrimayum},\ and\ \citenamefont {Or\'us}}]{RevModPhys.93.015008}%
  \BibitemOpen
  \bibfield  {author} {\bibinfo {author} {\bibfnamefont {H.}~\bibnamefont {Weimer}}, \bibinfo {author} {\bibfnamefont {A.}~\bibnamefont {Kshetrimayum}},\ and\ \bibinfo {author} {\bibfnamefont {R.}~\bibnamefont {Or\'us}},\ }\bibfield  {title} {\bibinfo {title} {Simulation methods for open quantum many-body systems},\ }\href {https://doi.org/10.1103/RevModPhys.93.015008} {\bibfield  {journal} {\bibinfo  {journal} {Rev. Mod. Phys.}\ }\textbf {\bibinfo {volume} {93}},\ \bibinfo {pages} {015008} (\bibinfo {year} {2021})}\BibitemShut {NoStop}%
\bibitem [{\citenamefont {Lacroix}\ \emph {et~al.}(2026)\citenamefont {Lacroix}, \citenamefont {Burgess}, \citenamefont {Lorenzoni}, \citenamefont {Wiercinski}, \citenamefont {Damezin}, \citenamefont {Lim}, \citenamefont {Tamascelli}, \citenamefont {Chin}, \citenamefont {Cygorek}, \citenamefont {Lovett}, \citenamefont {Keeling}, \citenamefont {Huelga}, \citenamefont {Plenio},\ and\ \citenamefont {Gauger}}]{lacroix2026tensornetworkmethodsnonperturbative}%
  \BibitemOpen
  \bibfield  {author} {\bibinfo {author} {\bibfnamefont {T.}~\bibnamefont {Lacroix}}, \bibinfo {author} {\bibfnamefont {A.}~\bibnamefont {Burgess}}, \bibinfo {author} {\bibfnamefont {N.}~\bibnamefont {Lorenzoni}}, \bibinfo {author} {\bibfnamefont {J.}~\bibnamefont {Wiercinski}}, \bibinfo {author} {\bibfnamefont {K.}~\bibnamefont {Damezin}}, \bibinfo {author} {\bibfnamefont {J.}~\bibnamefont {Lim}}, \bibinfo {author} {\bibfnamefont {D.}~\bibnamefont {Tamascelli}}, \bibinfo {author} {\bibfnamefont {A.~W.}\ \bibnamefont {Chin}}, \bibinfo {author} {\bibfnamefont {M.}~\bibnamefont {Cygorek}}, \bibinfo {author} {\bibfnamefont {B.~W.}\ \bibnamefont {Lovett}}, \bibinfo {author} {\bibfnamefont {J.}~\bibnamefont {Keeling}}, \bibinfo {author} {\bibfnamefont {S.~F.}\ \bibnamefont {Huelga}}, \bibinfo {author} {\bibfnamefont {M.~B.}\ \bibnamefont {Plenio}},\ and\ \bibinfo {author} {\bibfnamefont {E.~M.}\ \bibnamefont {Gauger}},\ }\href {https://arxiv.org/abs/2608.09850} {\bibinfo {title} {Tensor network methods for
  non-perturbative dynamics of open quantum systems}} (\bibinfo {year} {2026}),\ \Eprint {https://arxiv.org/abs/2608.09850} {arXiv:2608.09850 [quant-ph]} \BibitemShut {NoStop}%
\bibitem [{\citenamefont {Kliesch}\ \emph {et~al.}(2014)\citenamefont {Kliesch}, \citenamefont {Gross},\ and\ \citenamefont {Eisert}}]{PhysRevLett.113.160503}%
  \BibitemOpen
  \bibfield  {author} {\bibinfo {author} {\bibfnamefont {M.}~\bibnamefont {Kliesch}}, \bibinfo {author} {\bibfnamefont {D.}~\bibnamefont {Gross}},\ and\ \bibinfo {author} {\bibfnamefont {J.}~\bibnamefont {Eisert}},\ }\bibfield  {title} {\bibinfo {title} {Matrix-product operators and states: {NP}-hardness and undecidability},\ }\href {https://doi.org/10.1103/PhysRevLett.113.160503} {\bibfield  {journal} {\bibinfo  {journal} {Phys. Rev. Lett.}\ }\textbf {\bibinfo {volume} {113}},\ \bibinfo {pages} {160503} (\bibinfo {year} {2014})}\BibitemShut {NoStop}%
\bibitem [{\citenamefont {Cui}\ \emph {et~al.}(2015)\citenamefont {Cui}, \citenamefont {Cirac},\ and\ \citenamefont {Ba{\~n}uls}}]{cui2015variational}%
  \BibitemOpen
  \bibfield  {author} {\bibinfo {author} {\bibfnamefont {J.}~\bibnamefont {Cui}}, \bibinfo {author} {\bibfnamefont {J.~I.}\ \bibnamefont {Cirac}},\ and\ \bibinfo {author} {\bibfnamefont {M.~C.}\ \bibnamefont {Ba{\~n}uls}},\ }\bibfield  {title} {\bibinfo {title} {Variational matrix product operators for the steady state of dissipative quantum systems},\ }\href {https://doi.org/10.1103/PhysRevLett.114.220601} {\bibfield  {journal} {\bibinfo  {journal} {Phys. Rev. Lett.}\ }\textbf {\bibinfo {volume} {114}},\ \bibinfo {pages} {220601} (\bibinfo {year} {2015})}\BibitemShut {NoStop}%
\bibitem [{\citenamefont {Mascarenhas}\ \emph {et~al.}(2015)\citenamefont {Mascarenhas}, \citenamefont {Flayac},\ and\ \citenamefont {Savona}}]{PhysRevA.92.022116}%
  \BibitemOpen
  \bibfield  {author} {\bibinfo {author} {\bibfnamefont {E.}~\bibnamefont {Mascarenhas}}, \bibinfo {author} {\bibfnamefont {H.}~\bibnamefont {Flayac}},\ and\ \bibinfo {author} {\bibfnamefont {V.}~\bibnamefont {Savona}},\ }\bibfield  {title} {\bibinfo {title} {Matrix-product-operator approach to the nonequilibrium steady state of driven-dissipative quantum arrays},\ }\href {https://doi.org/10.1103/PhysRevA.92.022116} {\bibfield  {journal} {\bibinfo  {journal} {Phys. Rev. A}\ }\textbf {\bibinfo {volume} {92}},\ \bibinfo {pages} {022116} (\bibinfo {year} {2015})}\BibitemShut {NoStop}%
\bibitem [{\citenamefont {Vidal}(2004)}]{vidal_efficient_2004}%
  \BibitemOpen
  \bibfield  {author} {\bibinfo {author} {\bibfnamefont {G.}~\bibnamefont {Vidal}},\ }\bibfield  {title} {\bibinfo {title} {Efficient simulation of one-dimensional quantum many-body systems},\ }\href {https://doi.org/10.1103/PhysRevLett.93.040502} {\bibfield  {journal} {\bibinfo  {journal} {Phys. Rev. Lett.}\ }\textbf {\bibinfo {volume} {93}},\ \bibinfo {pages} {040502} (\bibinfo {year} {2004})}\BibitemShut {NoStop}%
\bibitem [{\citenamefont {de~las Cuevas}\ \emph {et~al.}(2013)\citenamefont {de~las Cuevas}, \citenamefont {Schuch}, \citenamefont {P{\'e}rez-Garc{\'i}a},\ and\ \citenamefont {Cirac}}]{Cuevas_2013}%
  \BibitemOpen
  \bibfield  {author} {\bibinfo {author} {\bibfnamefont {G.}~\bibnamefont {de~las Cuevas}}, \bibinfo {author} {\bibfnamefont {N.}~\bibnamefont {Schuch}}, \bibinfo {author} {\bibfnamefont {D.}~\bibnamefont {P{\'e}rez-Garc{\'i}a}},\ and\ \bibinfo {author} {\bibfnamefont {J.~I.}\ \bibnamefont {Cirac}},\ }\bibfield  {title} {\bibinfo {title} {Purifications of multipartite states: limitations and constructive methods},\ }\href {https://doi.org/10.1088/1367-2630/15/12/123021} {\bibfield  {journal} {\bibinfo  {journal} {New Journal of Physics}\ }\textbf {\bibinfo {volume} {15}},\ \bibinfo {pages} {123021} (\bibinfo {year} {2013})}\BibitemShut {NoStop}%
\bibitem [{\citenamefont {Prosen}(2011)}]{PhysRevLett.107.137201}%
  \BibitemOpen
  \bibfield  {author} {\bibinfo {author} {\bibfnamefont {T.}~\bibnamefont {Prosen}},\ }\bibfield  {title} {\bibinfo {title} {Exact nonequilibrium steady state of a strongly driven open {$XXZ$} chain},\ }\href {https://doi.org/10.1103/PhysRevLett.107.137201} {\bibfield  {journal} {\bibinfo  {journal} {Phys. Rev. Lett.}\ }\textbf {\bibinfo {volume} {107}},\ \bibinfo {pages} {137201} (\bibinfo {year} {2011})}\BibitemShut {NoStop}%
\bibitem [{\citenamefont {Molnar}\ \emph {et~al.}(2015)\citenamefont {Molnar}, \citenamefont {Schuch}, \citenamefont {Verstraete},\ and\ \citenamefont {Cirac}}]{PhysRevB.91.045138}%
  \BibitemOpen
  \bibfield  {author} {\bibinfo {author} {\bibfnamefont {A.}~\bibnamefont {Molnar}}, \bibinfo {author} {\bibfnamefont {N.}~\bibnamefont {Schuch}}, \bibinfo {author} {\bibfnamefont {F.}~\bibnamefont {Verstraete}},\ and\ \bibinfo {author} {\bibfnamefont {J.~I.}\ \bibnamefont {Cirac}},\ }\bibfield  {title} {\bibinfo {title} {Approximating {Gibbs} states of local hamiltonians efficiently with projected entangled pair states},\ }\href {https://doi.org/10.1103/PhysRevB.91.045138} {\bibfield  {journal} {\bibinfo  {journal} {Phys. Rev. B}\ }\textbf {\bibinfo {volume} {91}},\ \bibinfo {pages} {045138} (\bibinfo {year} {2015})}\BibitemShut {NoStop}%
\bibitem [{\citenamefont {Werner}\ \emph {et~al.}(2016)\citenamefont {Werner}, \citenamefont {Jaschke}, \citenamefont {Silvi}, \citenamefont {Kliesch}, \citenamefont {Calarco}, \citenamefont {Eisert},\ and\ \citenamefont {Montangero}}]{werner2016positive}%
  \BibitemOpen
  \bibfield  {author} {\bibinfo {author} {\bibfnamefont {A.~H.}\ \bibnamefont {Werner}}, \bibinfo {author} {\bibfnamefont {D.}~\bibnamefont {Jaschke}}, \bibinfo {author} {\bibfnamefont {P.}~\bibnamefont {Silvi}}, \bibinfo {author} {\bibfnamefont {M.}~\bibnamefont {Kliesch}}, \bibinfo {author} {\bibfnamefont {T.}~\bibnamefont {Calarco}}, \bibinfo {author} {\bibfnamefont {J.}~\bibnamefont {Eisert}},\ and\ \bibinfo {author} {\bibfnamefont {S.}~\bibnamefont {Montangero}},\ }\bibfield  {title} {\bibinfo {title} {Positive tensor network approach for simulating open quantum many-body systems},\ }\href {https://doi.org/10.1103/PhysRevLett.116.237201} {\bibfield  {journal} {\bibinfo  {journal} {Phys. Rev. Lett.}\ }\textbf {\bibinfo {volume} {116}},\ \bibinfo {pages} {237201} (\bibinfo {year} {2016})}\BibitemShut {NoStop}%
\bibitem [{\citenamefont {Hauschild}\ \emph {et~al.}(2018)\citenamefont {Hauschild}, \citenamefont {Leviatan}, \citenamefont {Bardarson}, \citenamefont {Altman}, \citenamefont {Zaletel},\ and\ \citenamefont {Pollmann}}]{Hauschild_Leviatan_Bardarson_Altman_Zaletel_Pollmann_2018}%
  \BibitemOpen
  \bibfield  {author} {\bibinfo {author} {\bibfnamefont {J.}~\bibnamefont {Hauschild}}, \bibinfo {author} {\bibfnamefont {E.}~\bibnamefont {Leviatan}}, \bibinfo {author} {\bibfnamefont {J.~H.}\ \bibnamefont {Bardarson}}, \bibinfo {author} {\bibfnamefont {E.}~\bibnamefont {Altman}}, \bibinfo {author} {\bibfnamefont {M.~P.}\ \bibnamefont {Zaletel}},\ and\ \bibinfo {author} {\bibfnamefont {F.}~\bibnamefont {Pollmann}},\ }\bibfield  {title} {\bibinfo {title} {Finding purifications with minimal entanglement},\ }\href {https://doi.org/10.1103/PhysRevB.98.235163} {\bibfield  {journal} {\bibinfo  {journal} {Phys. Rev. B}\ }\textbf {\bibinfo {volume} {98}},\ \bibinfo {pages} {235163} (\bibinfo {year} {2018})}\BibitemShut {NoStop}%
\bibitem [{\citenamefont {Guo}(2022)}]{PhysRevB.105.195152}%
  \BibitemOpen
  \bibfield  {author} {\bibinfo {author} {\bibfnamefont {C.}~\bibnamefont {Guo}},\ }\bibfield  {title} {\bibinfo {title} {Density matrix renormalization group algorithm for mixed quantum states},\ }\href {https://doi.org/10.1103/PhysRevB.105.195152} {\bibfield  {journal} {\bibinfo  {journal} {Phys. Rev. B}\ }\textbf {\bibinfo {volume} {105}},\ \bibinfo {pages} {195152} (\bibinfo {year} {2022})}\BibitemShut {NoStop}%
\bibitem [{\citenamefont {Dirac}(1930)}]{dirac_note_1930}%
  \BibitemOpen
  \bibfield  {author} {\bibinfo {author} {\bibfnamefont {P.~A.~M.}\ \bibnamefont {Dirac}},\ }\bibfield  {title} {\bibinfo {title} {Note on exchange phenomena in the {Thomas} atom},\ }\href {https://doi.org/10.1017/S0305004100016108} {\bibfield  {journal} {\bibinfo  {journal} {Mathematical Proceedings of the Cambridge Philosophical Society}\ }\textbf {\bibinfo {volume} {26}},\ \bibinfo {pages} {376} (\bibinfo {year} {1930})}\BibitemShut {NoStop}%
\bibitem [{\citenamefont {Frenkel}(1934)}]{frenkel_wave_1934}%
  \BibitemOpen
  \bibfield  {author} {\bibinfo {author} {\bibfnamefont {Y.}~\bibnamefont {Frenkel}},\ }\href@noop {} {\emph {\bibinfo {title} {Wave mechanics: advanced general theory}}},\ Vol.~\bibinfo {volume} {2}\ (\bibinfo  {publisher} {Clarendon Press},\ \bibinfo {address} {Oxford},\ \bibinfo {year} {1934})\BibitemShut {NoStop}%
\bibitem [{\citenamefont {Haegeman}\ \emph {et~al.}(2011)\citenamefont {Haegeman}, \citenamefont {Cirac}, \citenamefont {Osborne}, \citenamefont {Pi{\v{z}}orn}, \citenamefont {Verschelde},\ and\ \citenamefont {Verstraete}}]{haegeman_time-dependent_2011}%
  \BibitemOpen
  \bibfield  {author} {\bibinfo {author} {\bibfnamefont {J.}~\bibnamefont {Haegeman}}, \bibinfo {author} {\bibfnamefont {J.~I.}\ \bibnamefont {Cirac}}, \bibinfo {author} {\bibfnamefont {T.~J.}\ \bibnamefont {Osborne}}, \bibinfo {author} {\bibfnamefont {I.}~\bibnamefont {Pi{\v{z}}orn}}, \bibinfo {author} {\bibfnamefont {H.}~\bibnamefont {Verschelde}},\ and\ \bibinfo {author} {\bibfnamefont {F.}~\bibnamefont {Verstraete}},\ }\bibfield  {title} {\bibinfo {title} {Time-dependent variational principle for quantum lattices},\ }\href {https://doi.org/10.1103/PhysRevLett.107.070601} {\bibfield  {journal} {\bibinfo  {journal} {Phys. Rev. Lett.}\ }\textbf {\bibinfo {volume} {107}},\ \bibinfo {pages} {070601} (\bibinfo {year} {2011})}\BibitemShut {NoStop}%
\bibitem [{\citenamefont {Paeckel}\ \emph {et~al.}(2019)\citenamefont {Paeckel}, \citenamefont {K{\"o}hler}, \citenamefont {Swoboda}, \citenamefont {Manmana}, \citenamefont {Schollw{\"o}ck},\ and\ \citenamefont {Hubig}}]{paeckel_time-evolution_2019}%
  \BibitemOpen
  \bibfield  {author} {\bibinfo {author} {\bibfnamefont {S.}~\bibnamefont {Paeckel}}, \bibinfo {author} {\bibfnamefont {T.}~\bibnamefont {K{\"o}hler}}, \bibinfo {author} {\bibfnamefont {A.}~\bibnamefont {Swoboda}}, \bibinfo {author} {\bibfnamefont {S.~R.}\ \bibnamefont {Manmana}}, \bibinfo {author} {\bibfnamefont {U.}~\bibnamefont {Schollw{\"o}ck}},\ and\ \bibinfo {author} {\bibfnamefont {C.}~\bibnamefont {Hubig}},\ }\bibfield  {title} {\bibinfo {title} {Time-evolution methods for matrix-product states},\ }\href {https://doi.org/10.1016/j.aop.2019.167998} {\bibfield  {journal} {\bibinfo  {journal} {Annals of Physics}\ }\textbf {\bibinfo {volume} {411}},\ \bibinfo {pages} {167998} (\bibinfo {year} {2019})}\BibitemShut {NoStop}%
\bibitem [{\citenamefont {Heller}(1976)}]{heller_time_1976}%
  \BibitemOpen
  \bibfield  {author} {\bibinfo {author} {\bibfnamefont {E.~J.}\ \bibnamefont {Heller}},\ }\bibfield  {title} {\bibinfo {title} {Time dependent variational approach to semiclassical dynamics},\ }\href {https://doi.org/10.1063/1.431911} {\bibfield  {journal} {\bibinfo  {journal} {J. Chem. Phys.}\ }\textbf {\bibinfo {volume} {64}},\ \bibinfo {pages} {63} (\bibinfo {year} {1976})}\BibitemShut {NoStop}%
\bibitem [{\citenamefont {Joubert-Doriol}\ and\ \citenamefont {Izmaylov}(2015)}]{joubert-doriol_problem-free_2015}%
  \BibitemOpen
  \bibfield  {author} {\bibinfo {author} {\bibfnamefont {L.}~\bibnamefont {Joubert-Doriol}}\ and\ \bibinfo {author} {\bibfnamefont {A.~F.}\ \bibnamefont {Izmaylov}},\ }\bibfield  {title} {\bibinfo {title} {Problem-free time-dependent variational principle for open quantum systems},\ }\href {https://doi.org/10.1063/1.4916384} {\bibfield  {journal} {\bibinfo  {journal} {J. Chem. Phys.}\ }\textbf {\bibinfo {volume} {142}},\ \bibinfo {pages} {134107} (\bibinfo {year} {2015})}\BibitemShut {NoStop}%
\bibitem [{\citenamefont {Reh}\ \emph {et~al.}(2021)\citenamefont {Reh}, \citenamefont {Schmitt},\ and\ \citenamefont {Gärttner}}]{reh_time-dependent_2021}%
  \BibitemOpen
  \bibfield  {author} {\bibinfo {author} {\bibfnamefont {M.}~\bibnamefont {Reh}}, \bibinfo {author} {\bibfnamefont {M.}~\bibnamefont {Schmitt}},\ and\ \bibinfo {author} {\bibfnamefont {M.}~\bibnamefont {Gärttner}},\ }\bibfield  {title} {\bibinfo {title} {Time-{Dependent} {Variational} {Principle} for {Open} {Quantum} {Systems} with {Artificial} {Neural} {Networks}},\ }\href {https://doi.org/10.1103/PhysRevLett.127.230501} {\bibfield  {journal} {\bibinfo  {journal} {Phys. Rev. Lett.}\ }\textbf {\bibinfo {volume} {127}},\ \bibinfo {pages} {230501} (\bibinfo {year} {2021})}\BibitemShut {NoStop}%
\bibitem [{\citenamefont {Houdayer}\ and\ \citenamefont {Misguich}(2026)}]{houdayer_tensormixedstates_2026}%
  \BibitemOpen
  \bibfield  {author} {\bibinfo {author} {\bibfnamefont {J.}~\bibnamefont {Houdayer}}\ and\ \bibinfo {author} {\bibfnamefont {G.}~\bibnamefont {Misguich}},\ }\bibfield  {title} {\bibinfo {title} {{TensorMixedStates}: {A} {Julia} library for simulating pure and mixed quantum states using matrix product states},\ }\href {https://doi.org/10.21468/SciPostPhysCodeb.72} {\bibfield  {journal} {\bibinfo  {journal} {SciPost Physics Codebases}\ ,\ \bibinfo {pages} {072}} (\bibinfo {year} {2026})}\BibitemShut {NoStop}%
\bibitem [{\citenamefont {Suzuki}(1976)}]{suzuki_generalized_1976}%
  \BibitemOpen
  \bibfield  {author} {\bibinfo {author} {\bibfnamefont {M.}~\bibnamefont {Suzuki}},\ }\bibfield  {title} {\bibinfo {title} {Generalized {Trotter}'s formula and systematic approximants of exponential operators and inner derivations with applications to many-body problems},\ }\href {https://doi.org/10.1007/BF01609348} {\bibfield  {journal} {\bibinfo  {journal} {Communications in Mathematical Physics}\ }\textbf {\bibinfo {volume} {51}},\ \bibinfo {pages} {183} (\bibinfo {year} {1976})}\BibitemShut {NoStop}%
\bibitem [{\citenamefont {Suzuki}(1985)}]{suzuki_decomposition_1985}%
  \BibitemOpen
  \bibfield  {author} {\bibinfo {author} {\bibfnamefont {M.}~\bibnamefont {Suzuki}},\ }\bibfield  {title} {\bibinfo {title} {Decomposition formulas of exponential operators and {Lie} exponentials with some applications to quantum mechanics and statistical physics},\ }\href {https://doi.org/10.1063/1.526596} {\bibfield  {journal} {\bibinfo  {journal} {Journal of Mathematical Physics}\ }\textbf {\bibinfo {volume} {26}},\ \bibinfo {pages} {601} (\bibinfo {year} {1985})}\BibitemShut {NoStop}%
\bibitem [{\citenamefont {M{\"u}ller}\ \emph {et~al.}(2024)\citenamefont {M{\"u}ller}, \citenamefont {Ayral},\ and\ \citenamefont {Bertrand}}]{muller2024enablinglargedepthsimulationnoisy}%
  \BibitemOpen
  \bibfield  {author} {\bibinfo {author} {\bibfnamefont {A.}~\bibnamefont {M{\"u}ller}}, \bibinfo {author} {\bibfnamefont {T.}~\bibnamefont {Ayral}},\ and\ \bibinfo {author} {\bibfnamefont {C.}~\bibnamefont {Bertrand}},\ }\href {https://arxiv.org/abs/2403.00152} {\bibinfo {title} {Enabling large-depth simulation of noisy quantum circuits with positive tensor networks}} (\bibinfo {year} {2024}),\ \Eprint {https://arxiv.org/abs/2403.00152} {arXiv:2403.00152 [quant-ph]} \BibitemShut {NoStop}%
\bibitem [{\citenamefont {Godinez-Ramirez}\ \emph {et~al.}(2025)\citenamefont {Godinez-Ramirez}, \citenamefont {Milbradt},\ and\ \citenamefont {Mendl}}]{kztw-ywxr}%
  \BibitemOpen
  \bibfield  {author} {\bibinfo {author} {\bibfnamefont {E.}~\bibnamefont {Godinez-Ramirez}}, \bibinfo {author} {\bibfnamefont {R.~M.}\ \bibnamefont {Milbradt}},\ and\ \bibinfo {author} {\bibfnamefont {C.~B.}\ \bibnamefont {Mendl}},\ }\bibfield  {title} {\bibinfo {title} {{Riemannian} approach to the {Lindbladian} dynamics of a locally purified tensor network},\ }\href {https://doi.org/10.1103/kztw-ywxr} {\bibfield  {journal} {\bibinfo  {journal} {Phys. Rev. A}\ }\textbf {\bibinfo {volume} {112}},\ \bibinfo {pages} {012224} (\bibinfo {year} {2025})}\BibitemShut {NoStop}%
\bibitem [{\citenamefont {Pichler}\ \emph {et~al.}(2015)\citenamefont {Pichler}, \citenamefont {Ramos}, \citenamefont {Daley},\ and\ \citenamefont {Zoller}}]{PhysRevA.91.042116}%
  \BibitemOpen
  \bibfield  {author} {\bibinfo {author} {\bibfnamefont {H.}~\bibnamefont {Pichler}}, \bibinfo {author} {\bibfnamefont {T.}~\bibnamefont {Ramos}}, \bibinfo {author} {\bibfnamefont {A.~J.}\ \bibnamefont {Daley}},\ and\ \bibinfo {author} {\bibfnamefont {P.}~\bibnamefont {Zoller}},\ }\bibfield  {title} {\bibinfo {title} {Quantum optics of chiral spin networks},\ }\href {https://doi.org/10.1103/PhysRevA.91.042116} {\bibfield  {journal} {\bibinfo  {journal} {Phys. Rev. A}\ }\textbf {\bibinfo {volume} {91}},\ \bibinfo {pages} {042116} (\bibinfo {year} {2015})}\BibitemShut {NoStop}%
\bibitem [{\citenamefont {Chu}\ \emph {et~al.}(2026)\citenamefont {Chu}, \citenamefont {Mamaev}, \citenamefont {Koppenh{\"o}fer}, \citenamefont {Yuan},\ and\ \citenamefont {Clerk}}]{qdh9-2pc7}%
  \BibitemOpen
  \bibfield  {author} {\bibinfo {author} {\bibfnamefont {A.}~\bibnamefont {Chu}}, \bibinfo {author} {\bibfnamefont {M.}~\bibnamefont {Mamaev}}, \bibinfo {author} {\bibfnamefont {M.}~\bibnamefont {Koppenh{\"o}fer}}, \bibinfo {author} {\bibfnamefont {M.}~\bibnamefont {Yuan}},\ and\ \bibinfo {author} {\bibfnamefont {A.~A.}\ \bibnamefont {Clerk}},\ }\bibfield  {title} {\bibinfo {title} {Reconfigurable dissipative entanglement between many spin ensembles: From robust quantum sensing to many-body state engineering},\ }\href {https://doi.org/10.1103/qdh9-2pc7} {\bibfield  {journal} {\bibinfo  {journal} {Physical Review X}\ }\textbf {\bibinfo {volume} {16}},\ \bibinfo {pages} {021047} (\bibinfo {year} {2026})}\BibitemShut {NoStop}%
\bibitem [{\citenamefont {Huelga}\ \emph {et~al.}(1997)\citenamefont {Huelga}, \citenamefont {Macchiavello}, \citenamefont {Pellizzari}, \citenamefont {Ekert}, \citenamefont {Plenio},\ and\ \citenamefont {Cirac}}]{PhysRevLett.79.3865}%
  \BibitemOpen
  \bibfield  {author} {\bibinfo {author} {\bibfnamefont {S.~F.}\ \bibnamefont {Huelga}}, \bibinfo {author} {\bibfnamefont {C.}~\bibnamefont {Macchiavello}}, \bibinfo {author} {\bibfnamefont {T.}~\bibnamefont {Pellizzari}}, \bibinfo {author} {\bibfnamefont {A.~K.}\ \bibnamefont {Ekert}}, \bibinfo {author} {\bibfnamefont {M.~B.}\ \bibnamefont {Plenio}},\ and\ \bibinfo {author} {\bibfnamefont {J.~I.}\ \bibnamefont {Cirac}},\ }\bibfield  {title} {\bibinfo {title} {Improvement of frequency standards with quantum entanglement},\ }\href {https://doi.org/10.1103/PhysRevLett.79.3865} {\bibfield  {journal} {\bibinfo  {journal} {Phys. Rev. Lett.}\ }\textbf {\bibinfo {volume} {79}},\ \bibinfo {pages} {3865} (\bibinfo {year} {1997})}\BibitemShut {NoStop}%
\bibitem [{\citenamefont {Lanta{\~n}o}\ \emph {et~al.}(2026)\citenamefont {Lanta{\~n}o}, \citenamefont {W{\'o}jtowicz}, \citenamefont {Huelga},\ and\ \citenamefont {Plenio}}]{lantano2026robustness}%
  \BibitemOpen
  \bibfield  {author} {\bibinfo {author} {\bibfnamefont {T.~B.}\ \bibnamefont {Lanta{\~n}o}}, \bibinfo {author} {\bibfnamefont {G.}~\bibnamefont {W{\'o}jtowicz}}, \bibinfo {author} {\bibfnamefont {S.~F.}\ \bibnamefont {Huelga}},\ and\ \bibinfo {author} {\bibfnamefont {M.~B.}\ \bibnamefont {Plenio}},\ }\href {https://arxiv.org/abs/2608.18757} {\bibinfo {title} {Robustness of spin state superpositions for noisy quantum metrology}} (\bibinfo {year} {2026}),\ \Eprint {https://arxiv.org/abs/2608.18757} {arXiv:2608.18757 [quant-ph]} \BibitemShut {NoStop}%
\bibitem [{\citenamefont {Dorner}(2012)}]{Dorner_2012}%
  \BibitemOpen
  \bibfield  {author} {\bibinfo {author} {\bibfnamefont {U.}~\bibnamefont {Dorner}},\ }\bibfield  {title} {\bibinfo {title} {Quantum frequency estimation with trapped ions and atoms},\ }\href {https://doi.org/10.1088/1367-2630/14/4/043011} {\bibfield  {journal} {\bibinfo  {journal} {New Journal of Physics}\ }\textbf {\bibinfo {volume} {14}},\ \bibinfo {pages} {043011} (\bibinfo {year} {2012})}\BibitemShut {NoStop}%
\bibitem [{\citenamefont {Ilias}\ \emph {et~al.}(2022)\citenamefont {Ilias}, \citenamefont {Yang}, \citenamefont {Huelga},\ and\ \citenamefont {Plenio}}]{PRXQuantum.3.010354}%
  \BibitemOpen
  \bibfield  {author} {\bibinfo {author} {\bibfnamefont {T.}~\bibnamefont {Ilias}}, \bibinfo {author} {\bibfnamefont {D.}~\bibnamefont {Yang}}, \bibinfo {author} {\bibfnamefont {S.~F.}\ \bibnamefont {Huelga}},\ and\ \bibinfo {author} {\bibfnamefont {M.~B.}\ \bibnamefont {Plenio}},\ }\bibfield  {title} {\bibinfo {title} {Criticality-enhanced quantum sensing via continuous measurement},\ }\href {https://doi.org/10.1103/PRXQuantum.3.010354} {\bibfield  {journal} {\bibinfo  {journal} {PRX Quantum}\ }\textbf {\bibinfo {volume} {3}},\ \bibinfo {pages} {010354} (\bibinfo {year} {2022})}\BibitemShut {NoStop}%
\bibitem [{\citenamefont {Yang}\ \emph {et~al.}(2026)\citenamefont {Yang}, \citenamefont {Chi}, \citenamefont {Li},\ and\ \citenamefont {Lin}}]{yang2026gaugedoptimizationlocallypurified}%
  \BibitemOpen
  \bibfield  {author} {\bibinfo {author} {\bibfnamefont {Y.}~\bibnamefont {Yang}}, \bibinfo {author} {\bibfnamefont {R.}~\bibnamefont {Chi}}, \bibinfo {author} {\bibfnamefont {H.-E.}\ \bibnamefont {Li}},\ and\ \bibinfo {author} {\bibfnamefont {L.}~\bibnamefont {Lin}},\ }\href {https://arxiv.org/abs/2612.01220} {\bibinfo {title} {Gauged optimization of locally purified density operators}} (\bibinfo {year} {2026}),\ \Eprint {https://arxiv.org/abs/2612.01220} {arXiv:2612.01220 [quant-ph]} \BibitemShut {NoStop}%
\bibitem [{\citenamefont {Jamadagni}\ and\ \citenamefont {Dumitrescu}(2026)}]{jamadagni2026disentanglersjlalgorithmsapplications}%
  \BibitemOpen
  \bibfield  {author} {\bibinfo {author} {\bibfnamefont {A.}~\bibnamefont {Jamadagni}}\ and\ \bibinfo {author} {\bibfnamefont {E.}~\bibnamefont {Dumitrescu}},\ }\href {https://arxiv.org/abs/2612.06071} {\bibinfo {title} {Disentanglers.jl --- algorithms, applications, and profiling at scale}} (\bibinfo {year} {2026}),\ \Eprint {https://arxiv.org/abs/2612.06071} {arXiv:2612.06071 [quant-ph]} \BibitemShut {NoStop}%
\bibitem [{\citenamefont {Yang}\ and\ \citenamefont {White}(2020)}]{yang_time-dependent_2020}%
  \BibitemOpen
  \bibfield  {author} {\bibinfo {author} {\bibfnamefont {M.}~\bibnamefont {Yang}}\ and\ \bibinfo {author} {\bibfnamefont {S.~R.}\ \bibnamefont {White}},\ }\bibfield  {title} {\bibinfo {title} {Time-dependent variational principle with ancillary {Krylov} subspace},\ }\href {https://doi.org/10.1103/PhysRevB.102.094315} {\bibfield  {journal} {\bibinfo  {journal} {Phys. Rev. B}\ }\textbf {\bibinfo {volume} {102}},\ \bibinfo {pages} {094315} (\bibinfo {year} {2020})}\BibitemShut {NoStop}%
\bibitem [{\citenamefont {Dunnett}\ and\ \citenamefont {Chin}(2021)}]{dunnett_efficient_2021}%
  \BibitemOpen
  \bibfield  {author} {\bibinfo {author} {\bibfnamefont {A.~J.}\ \bibnamefont {Dunnett}}\ and\ \bibinfo {author} {\bibfnamefont {A.~W.}\ \bibnamefont {Chin}},\ }\bibfield  {title} {\bibinfo {title} {Efficient bond-adaptive approach for finite-temperature open quantum dynamics using the one-site time-dependent variational principle for matrix product states},\ }\href {https://doi.org/10.1103/PhysRevB.104.214302} {\bibfield  {journal} {\bibinfo  {journal} {Phys. Rev. B}\ }\textbf {\bibinfo {volume} {104}},\ \bibinfo {pages} {214302} (\bibinfo {year} {2021})}\BibitemShut {NoStop}%
\bibitem [{\citenamefont {Li}\ \emph {et~al.}(2024)\citenamefont {Li}, \citenamefont {Gleis},\ and\ \citenamefont {von Delft}}]{li_time-dependent_2024}%
  \BibitemOpen
  \bibfield  {author} {\bibinfo {author} {\bibfnamefont {J.-W.}\ \bibnamefont {Li}}, \bibinfo {author} {\bibfnamefont {A.}~\bibnamefont {Gleis}},\ and\ \bibinfo {author} {\bibfnamefont {J.}~\bibnamefont {von Delft}},\ }\bibfield  {title} {\bibinfo {title} {Time-{Dependent} {Variational} {Principle} with {Controlled} {Bond} {Expansion} for {Matrix} {Product} {States}},\ }\href {https://doi.org/10.1103/PhysRevLett.133.026401} {\bibfield  {journal} {\bibinfo  {journal} {Phys. Rev. Lett.}\ }\textbf {\bibinfo {volume} {133}},\ \bibinfo {pages} {026401} (\bibinfo {year} {2024})}\BibitemShut {NoStop}%
\bibitem [{\citenamefont {Murg}\ \emph {et~al.}(2010)\citenamefont {Murg}, \citenamefont {Verstraete}, \citenamefont {Legeza},\ and\ \citenamefont {Noack}}]{murg_simulating_2010}%
  \BibitemOpen
  \bibfield  {author} {\bibinfo {author} {\bibfnamefont {V.}~\bibnamefont {Murg}}, \bibinfo {author} {\bibfnamefont {F.}~\bibnamefont {Verstraete}}, \bibinfo {author} {\bibfnamefont {{\"O}.}~\bibnamefont {Legeza}},\ and\ \bibinfo {author} {\bibfnamefont {R.~M.}\ \bibnamefont {Noack}},\ }\bibfield  {title} {\bibinfo {title} {Simulating strongly correlated quantum systems with tree tensor networks},\ }\href {https://doi.org/10.1103/PhysRevB.82.205105} {\bibfield  {journal} {\bibinfo  {journal} {Phys. Rev. B}\ }\textbf {\bibinfo {volume} {82}},\ \bibinfo {pages} {205105} (\bibinfo {year} {2010})}\BibitemShut {NoStop}%
\bibitem [{\citenamefont {Sulz}\ \emph {et~al.}(2024)\citenamefont {Sulz}, \citenamefont {Lubich}, \citenamefont {Ceruti}, \citenamefont {Lesanovsky},\ and\ \citenamefont {Carollo}}]{sulz_numerical_2024}%
  \BibitemOpen
  \bibfield  {author} {\bibinfo {author} {\bibfnamefont {D.}~\bibnamefont {Sulz}}, \bibinfo {author} {\bibfnamefont {C.}~\bibnamefont {Lubich}}, \bibinfo {author} {\bibfnamefont {G.}~\bibnamefont {Ceruti}}, \bibinfo {author} {\bibfnamefont {I.}~\bibnamefont {Lesanovsky}},\ and\ \bibinfo {author} {\bibfnamefont {F.}~\bibnamefont {Carollo}},\ }\bibfield  {title} {\bibinfo {title} {Numerical simulation of long-range open quantum many-body dynamics with tree tensor networks},\ }\href {https://doi.org/10.1103/PhysRevA.109.022420} {\bibfield  {journal} {\bibinfo  {journal} {Phys. Rev. A}\ }\textbf {\bibinfo {volume} {109}},\ \bibinfo {pages} {022420} (\bibinfo {year} {2024})}\BibitemShut {NoStop}%
\bibitem [{\citenamefont {Krinitsin}\ \emph {et~al.}(2025)\citenamefont {Krinitsin}, \citenamefont {Tausendpfund}, \citenamefont {Heyl}, \citenamefont {Rizzi},\ and\ \citenamefont {Schmitt}}]{krinitsin_time_2025}%
  \BibitemOpen
  \bibfield  {author} {\bibinfo {author} {\bibfnamefont {W.}~\bibnamefont {Krinitsin}}, \bibinfo {author} {\bibfnamefont {N.}~\bibnamefont {Tausendpfund}}, \bibinfo {author} {\bibfnamefont {M.}~\bibnamefont {Heyl}}, \bibinfo {author} {\bibfnamefont {M.}~\bibnamefont {Rizzi}},\ and\ \bibinfo {author} {\bibfnamefont {M.}~\bibnamefont {Schmitt}},\ }\bibfield  {title} {\bibinfo {title} {Time evolution of the quantum {Ising} model in two dimensions using tree tensor networks},\ }\href {https://doi.org/10.1103/kj16-sqcm} {\bibfield  {journal} {\bibinfo  {journal} {Phys. Rev. B}\ }\textbf {\bibinfo {volume} {112}},\ \bibinfo {pages} {134310} (\bibinfo {year} {2025})}\BibitemShut {NoStop}%
\bibitem [{\citenamefont {Bauernfeind}\ and\ \citenamefont {Aichhorn}(2020)}]{bauernfeind_time_2020}%
  \BibitemOpen
  \bibfield  {author} {\bibinfo {author} {\bibfnamefont {D.}~\bibnamefont {Bauernfeind}}\ and\ \bibinfo {author} {\bibfnamefont {M.}~\bibnamefont {Aichhorn}},\ }\bibfield  {title} {\bibinfo {title} {Time dependent variational principle for tree tensor networks},\ }\href {https://doi.org/10.21468/SciPostPhys.8.2.024} {\bibfield  {journal} {\bibinfo  {journal} {SciPost Physics}\ }\textbf {\bibinfo {volume} {8}},\ \bibinfo {pages} {024} (\bibinfo {year} {2020})}\BibitemShut {NoStop}%
\bibitem [{\citenamefont {Arceci}\ \emph {et~al.}(2022)\citenamefont {Arceci}, \citenamefont {Silvi},\ and\ \citenamefont {Montangero}}]{PhysRevLett.128.040501}%
  \BibitemOpen
  \bibfield  {author} {\bibinfo {author} {\bibfnamefont {L.}~\bibnamefont {Arceci}}, \bibinfo {author} {\bibfnamefont {P.}~\bibnamefont {Silvi}},\ and\ \bibinfo {author} {\bibfnamefont {S.}~\bibnamefont {Montangero}},\ }\bibfield  {title} {\bibinfo {title} {Entanglement of formation of mixed many-body quantum states via tree tensor operators},\ }\href {https://doi.org/10.1103/PhysRevLett.128.040501} {\bibfield  {journal} {\bibinfo  {journal} {Phys. Rev. Lett.}\ }\textbf {\bibinfo {volume} {128}},\ \bibinfo {pages} {040501} (\bibinfo {year} {2022})}\BibitemShut {NoStop}%
\bibitem [{\citenamefont {Fishman}\ \emph {et~al.}(2022)\citenamefont {Fishman}, \citenamefont {White},\ and\ \citenamefont {Stoudenmire}}]{itensor}%
  \BibitemOpen
  \bibfield  {author} {\bibinfo {author} {\bibfnamefont {M.}~\bibnamefont {Fishman}}, \bibinfo {author} {\bibfnamefont {S.~R.}\ \bibnamefont {White}},\ and\ \bibinfo {author} {\bibfnamefont {E.~M.}\ \bibnamefont {Stoudenmire}},\ }\bibfield  {title} {\bibinfo {title} {The {ITensor} software library for tensor network calculations},\ }\href {https://doi.org/10.21468/SciPostPhysCodeb.4} {\bibfield  {journal} {\bibinfo  {journal} {SciPost Physics Codebases}\ ,\ \bibinfo {pages} {4}} (\bibinfo {year} {2022})}\BibitemShut {NoStop}%
\end{thebibliography}
\end{document}